\documentclass[journal]{IEEEtran}
\usepackage{cite}
\usepackage{graphicx}
\usepackage{epstopdf}
\usepackage{url}
\usepackage[cmex10]{amsmath}
\usepackage{amsmath,amsthm,amsfonts,amssymb,latexsym,extarrows,booktabs,array}
\usepackage{subfigure}
\usepackage{threeparttable}
\usepackage{mathrsfs}
\usepackage[mathscr]{euscript}
\usepackage{multicol}
\usepackage{stfloats}
\usepackage{algorithm}
\usepackage{algorithmic}
\usepackage{accents}
\usepackage{xcolor}
\usepackage{diagbox}  
\usepackage{lipsum,amsmath}
\usepackage{cuted}
\usepackage{bm}
\usepackage{times}
\usepackage[algo2e]{algorithm2e}
\usepackage{multirow}
\usepackage{makecell}
\usepackage{color}
\usepackage{mathtools}     
\theoremstyle{definition}%

\theoremstyle{remark}

\allowdisplaybreaks[1]
\begin{document}
	\title{Constructive Interference Precoding for SIM-Assisted Multiuser SWIPT Systems}
	\bstctlcite{BSTcontrol}
	\author{
		Shuzhen~Yuan,~Chao~Zhang,~Jiancheng~An, and~Ang~Li
		\thanks{Shuzhen Yuan, Chao Zhang, and Ang Li are with the School of Information and Communications Engineering, Xi'an Jiaotong University, Xi'an, China (e-mail: 3124152042@stu.xjtu.edu.cn, chaozhang@xjtu.edu.cn, ang.li.2020@xjtu.edu.cn)}
		\thanks{Jiancheng An is with the School of Electronic Science and Engineering,
	University of Electronic Science and Technology of China (UESTC), Chengdu
	611731, China (e-mail: jiancheng.an@uestc.edu.cn).}

	}
	
	\markboth{}%
	{}

	\maketitle
	
\begin{abstract}		

Stacked intelligent metasurfaces (SIMs), which are capable of multi-layer wave manipulation beyond conventional single-layer reconfigurable intelligent surfaces (RISs), offer great potential for simultaneous wireless information and power transfer (SWIPT). To achieve more refined transmission performance, we investigate constructive interference  precoding (CIP) designs for SIM-assisted multiuser SWIPT systems. To fully exploit the degrees of freedom (DoFs) for partitioning interference-shaping and beamforming operations between the base station (BS) and SIM, we propose three CIP  transmission schemes to accommodate different tradeoffs between communication performance and hardware capabilities. For each scheme, we develop a transmit power minimization problem subject to signal-to-interference-plus-noise ratio (SINR) and energy harvesting (EH) constraints for Internet of Things (IoT) users and develop a unified iterative optimization framework to address the resulting nonconvexity. For fair comparison, we further construct a benchmark scheme adopting block-level beamforming at the BS and block-level phase shifting at the SIM, which can also be solved via the proposed unified framework. Simulation results demonstrate the reliable convergence of the proposed algorithm. It is also shown that CIP can significantly reduce transmit power, and SIM-side interference shaping yields larger gains than BS-side CIP alone.
	\end{abstract}

	\begin{IEEEkeywords}
		 Simultaneous wireless information and power transfer (SWIPT), constructive interference precoding (CIP), stacked intelligent metasurfaces (SIMs),  symbol-level precoding (SLP).
	\end{IEEEkeywords}

	\section{Introduction}
\IEEEPARstart{W}{ith} the rapid development of the Internet of Things (IoT), a large number of low-power devices have been deployed in various applications, including smart cities, industrial monitoring, and environmental sensing \cite{Shafique2020}. Large-scale IoT networks face significant energy supply challenges, as the limited battery capacity of conventional IoT devices makes long-term unattended operation difficult. Frequent battery replacement incurs substantial labor costs and increases the maintenance burden of large-scale IoT networks \cite{Williams2021}.
To alleviate such persistent energy bottlenecks, simultaneous wireless information and power transfer (SWIPT) has emerged as a transformative transmission paradigm. SWIPT enables a single radio-frequency (RF) waveform to convey both information and energy, allowing IoT devices to harvest energy from the received RF signals while decoding the transmitted information \cite{Hossain2019,Ponnimbaduge2018,Ashraf2021}. 
Nevertheless, wireless channel fading poses significant challenges to the practical deployment of SWIPT systems. Energy harvesting (EH) typically requires a much higher received power level than information decoding (ID) to operate efficiently. Such conflicting requirements introduce the well-known energy-rate (E-R) tradeoff in SWIPT architectures. Therefore, minimizing the transmit power at the base station (BS) while satisfying the ID and EH requirements of IoT users is an important design objective. To boost the efficiency of SWIPT,  multiple-input multiple-output (MIMO) technology is widely adopted \cite{Claessens2018,ZhangRui2013}. However, achieving substantial array gains often requires several antennas at the BS, leading to increased hardware costs and power consumption. Such drawbacks may hinder the low-cost and low-power deployment of IoT networks \cite{Björnson2016}.

Recently, reconfigurable intelligent surfaces (RISs) have been widely recognized as a cost-effective passive solution to dynamically tailor wireless propagation channels with low power consumption \cite{Basar2024,LiuYuanwei2021}. Each RIS element independently tunes the phase of impinging electromagnetic waves, enabling flexible reshaping of communication links to jointly satisfy distinct ID and EH demands for IoT users. Building on RIS technology, stacked intelligent metasurfaces (SIMs) have been proposed as a multilayer architecture that enables sophisticated signal processing directly in the electromagnetic wave domain \cite{AnJiancheng2023a,LiuHao2025,LiZheao2026,ShiEnyu2026}. Analogous to layered neural network transformations, each SIM layer performs phase modulation, and the cascaded multi-layer structure collectively yields substantially expanded spatial degrees of freedom (DoFs). Nevertheless, sufficient spatial DoFs provided by SIM cannot independently achieve optimal joint ID-EH transmission performance, which heavily depends  on the matched precoding design for multi-user transmission to manage interference. Most existing studies on SIM-assisted multiuser transmission treat multiuser interference (MUI) as harmful and design precoding strategies to suppress it. Such mandatory interference cancelation wastes the RF energy carried by MUI and aggravates the inherent E-R tradeoff, forcing the BS to output higher transmit power to meet per-user service requirements.

Constructive interference precoding (CIP) offers a promising approach to address this limitation. By exploiting instantaneous channel state information (CSI) and knowledge of the transmitted data symbols, CIP adapts the transmit signals to constructively exploit MUI at the intended receivers\cite{LiAng2020}. For SWIPT, this coherent superposition brings two unique, mutually reinforcing benefits that are absent from conventional interference-canceling precoding schemes. For ID, CIP exploits MUI to enhance the received signal quality, thereby reducing the transmit power required to satisfy a given quality-of-service (QoS) target. More critically for EH, given a target QoS requirement for ID, more RF energy can be harvested to power IoT devices. 
 
Motivated by these potential benefits, this paper investigates CIP designs for SIM-assisted multiuser SWIPT systems and compares different precoding architectures in terms of the required BS transmit power. Specifically, our objective is to minimize the average BS downlink transmit power subject to individual signal-to-interference-plus-noise ratio (SINR) and harvested power constraints for all served IoT users.
\subsection{Related Works}
Metasurface-assisted SWIPT has become a well-established research field. To tackle the inherent E-R tradeoff in SWIPT  transmissions, the existing RIS-enabled literature falls into three distinct optimization frameworks. The first category prioritizes communication performance, where the sum rate or max-min user fairness is maximized subject to the minimum harvested-energy constraints at each IoT terminal \cite{WeiYayun2024,ZhaoYingxue2023,CaoFulong2025}. The second stream targets energy performance by optimizing the total or weighted harvested energy while strictly meeting predefined ID thresholds \cite{WuQingqing2020b}. Motivated by the low-power deployment requirements of large-scale IoT networks, the third research branch aims to minimize the total transmit power under joint ID and EH constraints for all IoT users \cite{WuQingqing2020a}.

To address the inherent half-space coverage limitation of conventional reflective-only RIS architectures, simultaneously transmitting and reflecting RIS (STAR-RIS) has been proposed to support joint information and energy transmission across full spatial regions \cite{ZhaoPengfei2022,FaramarziSajad2025,LiYixuan2024}. To attain richer spatial DoFs, SIMs, a multilayer extension of RISs, are introduced into SWIPT systems to implement native wave-domain beamforming, which increases harvested power without sacrificing spectral efficiency \cite{HuaThienDuc2026,AmiriMojtaba2025,HuaThienDuc2025}. Nevertheless, a critical common limitation exists across most reflective-RIS, STAR-RIS, and SIM-assisted SWIPT schemes: MUI is generally treated as undesired distortion and mitigated using interference suppression techniques. This design paradigm discards the extra RF power embedded in MUI, which can not contribute to ID, leading to inefficient utilization of transmission resources.

Against this backdrop, CIP provides an alternative symbol-level transmission strategy. By steering received waveforms into valid constructive regions of modulation constellations, CIP converts harmful MUI into beneficial signal components and improves ID performance without incurring additional transmit power \cite{LiAng2020}. Because of its interference-reuse property, CIP has been extended to various multifunctional wireless networks, including nonorthogonal multiple access (NOMA) \cite{WangWei2024}, integrated sensing and communication (ISAC) \cite{LiaoZihan2023}, and physical-layer security (PLS) \cite{Mayouche2019}. Building on these advances, several works develop CIP specifically for multiuser SWIPT systems built upon conventional multiantenna BS architectures. Specifically, \cite{Gautam2020} presents two symbol-level CIP schemes to reduce transmit power for static power-splitting multiple-input single-output (MISO) SWIPT systems. For general  multiuser downlink SWIPT systems with an adjustable power splitting coefficient, the authors of \cite{Timotheou2016a} develop second-order cone programming (SOCP) convex relaxation to tackle the nonconvex transmit power minimization problem. Furthermore, \cite{Khandaker2019} embeds artificial noise into CIP design to achieve secure SWIPT transmission against energy-harvesting eavesdroppers. Most existing multi-antenna CIP designs belong to symbol-level precoding (SLP), where the precoder is optimized symbol by symbol for a constructive combination of multiuser interference.

Nevertheless, conventional multi-antenna CIP systems incur high hardware costs and static power consumption, which contradict the low-cost deployment requirements of IoT networks. To alleviate such overhead, researchers leverage low-power RISs to assist BS-side CIP via joint active–passive beamforming. Among these contributions, the works in \cite{ZhangShuhang2024,YangJunwen2025} jointly optimize BS digital precoding and RIS phase shifts for CIP to minimize transmit power or improve energy efficiency, while the work in \cite{LiAng2020b} adopts CIP and develops greedy RIS phase tuning schemes to reduce the symbol error rate (SER). Accounting for the hardware limitation of RIS phase shifting, in \cite{LiuRang2021}, the symbol-level CIP is implemented at the BS,  whereas the RIS phase shifts are designed in a block-level manner. More recently, SIMs have been combined with CIP to further enhance wave-domain shaping capability. For instance, \cite{WangHetong2026} proposes a block-level wave-domain CIP scheme, which jointly optimizes SIM phase profiles, antenna selection, and power allocation. However, this work only focuses on communication transmission and does not incorporate SWIPT functionality to resolve the E-R tradeoff. To the best of our knowledge, a unified digital-wave domain framework that jointly harnesses SIM wavefront shaping and CIP to tackle the inherent E-R tradeoff for multiuser SWIPT has not been investigated in prior literature. For clarity, we summarize representative existing literature and compare them with our work in Table I.

\begin{table}[t]
		\centering
		\caption{Comparison with representative existing works}
		\label{tab:comparison}
		\begin{tabular}{|c|c|c|c|c|c|}
			\hline
			\textbf{Literature} & \textbf{RIS} & \textbf{SIM}  & \textbf{SWIPT} & \textbf{CIP} & \textbf{Objective} \\
			\hline
			\cite{WeiYayun2024,ZhaoYingxue2023,CaoFulong2025} &   $\checkmark$ & &  $\checkmark$  &   & Information Rate \\
			\hline
			\cite{WuQingqing2020b} &   $\checkmark$ & &  $\checkmark$  &   & Harvested Energy \\
			\hline
			\cite{WuQingqing2020a} &   $\checkmark$ & &  $\checkmark$  &   & Transmit power \\
			\hline
			\cite{AmiriMojtaba2025} &  &  $\checkmark$ &  $\checkmark$  &   &E-R Tradeoff\\
			\hline
			\cite{HuaThienDuc2026,HuaThienDuc2025} &  &  $\checkmark$ &  $\checkmark$  &   & Harvested Energy\\
			\hline
			\cite{LiuRang2021,YangJunwen2025} &$\checkmark$  &   &    &$\checkmark$   & Transmit power\\
			\hline
			\cite{LiAng2020b} &  $\checkmark$&   &  &  $\checkmark$   & Error Rate\\
			\hline
			\cite{ZhangShuhang2024} &  $\checkmark$&   &  &  $\checkmark$   & Energy Efficiency \\
			\hline
			\cite{WangHetong2026} &  &  $\checkmark$ &  &  $\checkmark$   & Error Rate\\
			\hline
			\cite{Gautam2020,Timotheou2016a,Khandaker2019} &  &  &  $\checkmark$ &  $\checkmark$   & Transmit power\\
			\hline 
			\textbf{This Work} &  &  $\checkmark$ &  $\checkmark$  &  $\checkmark$   & Transmit power\\
			\hline 
		\end{tabular}
	\end{table}

	
	\subsection{Contributions}
	\begin{figure*}[!t] 
		\centering
		\includegraphics[width=0.95\textwidth]{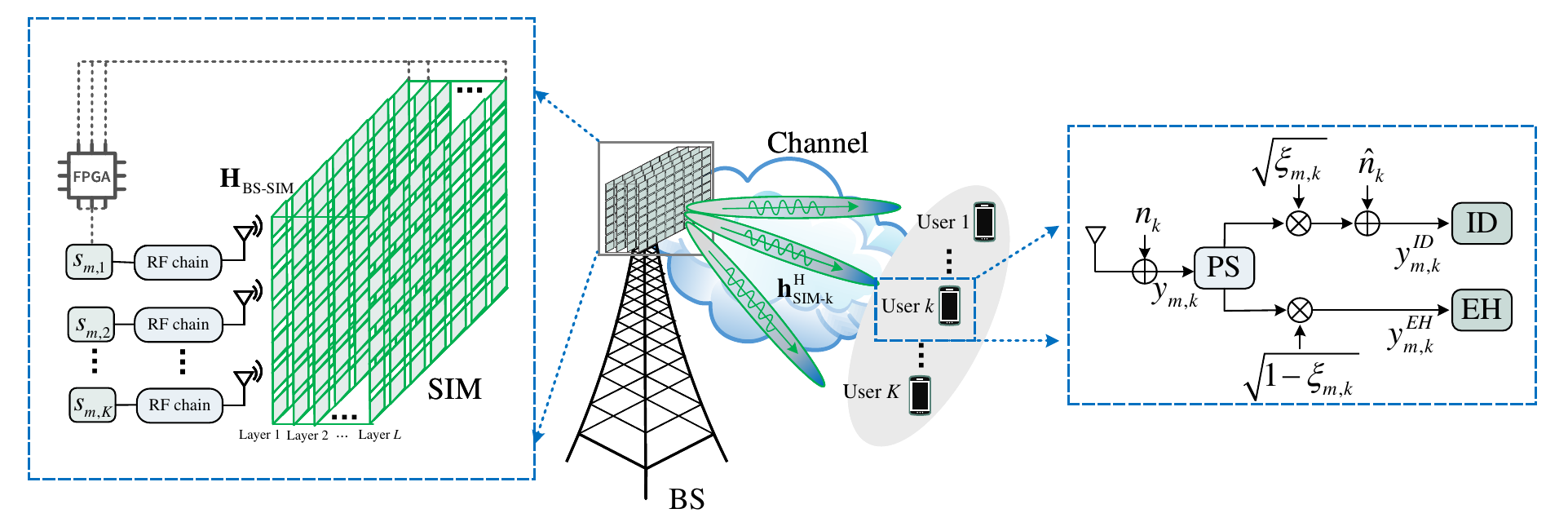} 
		\caption{An illustration of the considered SIM-aided multiuser MISO SWIPT system.}
		\label{fig:Model}
	\end{figure*}
To fully exploit the benefits of CIP in both ID and EH, we develop a SIM-enhanced CIP framework for multiuser SWIPT systems and propose three CIP schemes to accommodate different tradeoffs between achievable performance and hardware capabilities at BS and SIM. The main contributions of this paper are summarized as follows:
	\begin{itemize}
		\item To investigate CIP designs adapted to distinct hardware capabilities at the BS and SIM for SIM-aided SWIPT systems, we propose three transmission schemes: symbol-level precoding at BS with symbol-level phase-shifting at SIM (SP-SP), power allocation at BS with symbol-level phase-shifting at SIM (PA-SP), and symbol-level precoding at BS with  block-level phase-shifting at SIM (SP-BP). Moreover, for fair comparison, we also construct a benchmark scheme adopting block-level precoding/power allocation at BS and block-level phase-shifting at SIM (BP-BP/PA-BP).
		\item We formulate a transmit power minimization problem under per-user SINR and harvested-energy constraints and develop a penalty-based two-layer alternating optimization framework. This unified framework is applicable to all three transmission schemes with only minor modifications. We also analyze the computational complexity of the proposed algorithm for these problems.
		\item Numerical results demonstrate that the proposed CIP schemes significantly outperform the benchmarks in terms of  transmit power, particularly with increasing numbers of users and stringent SINR requirements. Increasing the number of SIM layers or elements further reduces the transmit power. Moreover, PA-SP achieves a performance close to SP-SP while substantially outperforming SP-BP, offering a more favorable tradeoff between transmit power and implementation complexity.

	\end{itemize}	
	\subsection{Organization and Notation}
	The remainder of this paper is organized as follows. Section II describes the system model. Section III details the proposed penalty-based two-layer iterative algorithm. Section IV introduces the benchmark schemes. Section V presents the numerical results, and Section VI concludes the paper.
	
	\textit{Notation:} Lowercase and uppercase boldface letters denote vectors and matrices, respectively. The superscripts $(\cdot)^T$, $(\cdot)^*$, and $(\cdot)^H$ denote transpose, conjugate, and conjugate transpose, respectively. For a vector $\mathbf{x}$, $\|\mathbf{x}\|$ represents its	Euclidean norm, and $\operatorname{diag}(\mathbf{x})$ forms a diagonal matrix with the entries of $\mathbf{x}$ on its main diagonal. For vectors, the inequality $\succeq$ is interpreted element-wise. $\mathbf{I}_N$ denotes the $N\times N$ identity matrix. $\Re\{\cdot\}$ and $\Im\{\cdot\}$ extract the real and imaginary parts of a complex quantity, respectively, where $j=\sqrt{-1}$ is the imaginary unit. The operators $\angle(\cdot)$ and $|\cdot|$ denote the phase angle and 
	magnitude of a complex quantity, respectively, while $\operatorname{sgn}(\cdot)$ denotes the sign function. Finally, $\mathcal{CN}(\mu,\sigma^2)$ represents a circularly symmetric complex Gaussian distribution	with mean $\mu$ and variance $\sigma^2$.

	\section{System Model}		
	We consider a multiuser MISO downlink network aided by a BS-integrated SIM, as depicted in Fig.~\ref{fig:Model}, where a $W$-antenna BS serves $K$ single-antenna IoT users. The SIM consists of $L$ stacked layers of reconfigurable metasurfaces, with each layer comprising $N$ passive transmissive elements. The SIM is mounted in front of the BS antenna array as a programmable antenna radome \cite{AnJiancheng2026}, with each RF chain feeding its corresponding antenna to radiate electromagnetic (EM) waves toward the first SIM layer. This space-fed architecture enables a large number of passive SIM elements to be excited by some RF chains, thereby reducing hardware complexity and RF-related power consumption \cite{AnJiancheng2026}. Throughout this work, we assume that the internal EM propagation matrices are known and that the perfect instantaneous CSI of the SIM-to-user links is available at the BS, so that we can explore the capability of CIP to enhance the performance limits of SIM-aided multiuser SWIPT systems, as in \cite{AmiriMojtaba2025,AnJiancheng2023a,AnJiancheng2023b}. For notational convenience, the index sets of the SIM layers, elements on each layer, BS antennas, and SWIPT users are defined as $\mathcal{L} = \{1,2,\ldots,L\}$, $\mathcal{N} = \{1,2,\ldots,N\}$, $\mathcal{W} = \{1,2,\ldots,W\}$, and $\mathcal{K} = \{1,2,\ldots,K\}$, respectively \footnote{For simplicity, we set \(W=K\), such that the BS precoding matrix is square, which simplifies the constructive interference region characterization. This corresponds to a fully loaded regime where each user receives a single independent data stream \cite{AnJiancheng2023a,WangHetong2026}. Note that this assumption is mainly for analytical convenience, and the proposed algorithm can be generalized to \(W\ge K\) with additional mathematical derivations.}.

	\subsection{Channel and Transmission Models}
	The near-field EM propagation from the BS antenna array to the first SIM layer is characterized by $\mathbf{H}_\text{BS-SIM} \in \mathbb{C}^{N\times W}$, whereas the wireless channel from the last SIM layer to  the user $k \in \mathcal{K}$ is given by $\mathbf{h}_{\text{SIM-}k}^H \in \mathbb{C}^{1\times N}$.\footnote{The wireless propagation channels are assumed to undergo quasi-static block fading, such that the channel matrices stay constant over each coherence interval and change independently across different blocks.} To facilitate the symbol-level CIP design, the data symbols for all users are assumed to be independently drawn from an $\Omega$-phase shift keying ($\Omega$-PSK) constellation,  leading to \(\Omega^K\) distinct multiuser symbol combinations. In this work, we consider one transmission block consisting of $M$ symbol intervals. Let $\mathcal{M} = \{1, 2, \dots, M\}$ collect the indices of transmitted symbols within this block. For the $m$-th symbol interval with $m \in \mathcal{M}$, the multiuser symbol vector is denoted by $\mathbf{s}_m = [s_{m,1}, s_{m,2}, \dots, s_{m,K}]^T \in \mathbb{C}^{K \times 1}$, which represents a specific realization drawn from the $\Omega^K$ candidate combinations.

	Owing to the fully passive nature of the SIM components and the objective of minimizing dielectric losses, each meta-atom is modeled to impose an ideal unit-amplitude phase response \cite{AmiriMojtaba2025,AnJiancheng2023a,AnJiancheng2023b,WangHetong2026}. For $\mathbf{s}_m$, the phase shift profile of the $l$-th metasurface layer with $l\in\mathcal{L}$ is dynamically configured as $\mathbf{\Theta}_{m,l} = \operatorname{diag}\left( \bm{\psi}_{m,l}\right)$, where $\bm{\psi}_{m,l} = \left[ e^{j\theta_{m,l,1}}, e^{j\theta_{m,l,2}}, \dots, e^{j\theta_{m,l,N}} \right]^T$ and $\theta_{m,l,n} \in [0, 2\pi)$ represents the phase shift applied by the $n$-th element on the layer $l$ for the $m$-th symbol combination. Furthermore, we denote the inter-layer propagation channel between the $(l-1)$-th and the $l$-th metasurface layers by $\mathbf{\Xi}_l$ for $l>1$, which characterizes the electromagnetic coupling and spatial diffraction within the SIM structure. By accounting for all inter-layer channels and the dynamic phase responses across all $L$ layers, the composite transmission matrix of the SIM for $\mathbf{s}_m$ is given by $\mathbf{G}_{\text{SIM},m}=\mathbf{\Theta}_{m,L} \mathbf{\Xi}_L \mathbf{\Theta}_{m,L-1} \mathbf{\Xi}_{L-1} \dots \mathbf{\Theta}_{m,2} \mathbf{\Xi}_2 \mathbf{\Theta}_{m,1}$.	For the $m$-th symbol combination, the BS tailors a dedicated precoding matrix $\mathbf{W}_m = [\mathbf{w}_{m,1}, \mathbf{w}_{m,2}, \dots, \mathbf{w}_{m,K}] \in \mathbb{C}^{W \times K}$, where $\mathbf{w}_{m,k} \in \mathbb{C}^{W \times 1}$ is the precoding vector assigned to user~$k$. Accordingly, the received signal at user~$k$ is 
	\begin{align}\label{eq:received-signal} 
		y_{m,k} = \mathbf{h}_{m,k}^{H} \mathbf{W}_m \mathbf{s}_m + n_k=\mathbf{h}_{m,k}^{H} \mathbf{x}_m + n_k,
	\end{align}
	where $\mathbf{h}_{m,k}^{H} = \mathbf{h}_{\text{SIM-}k}^H \mathbf{G}_{\text{SIM},m} \mathbf{H}_\text{BS-SIM} \in \mathbb{C}^{1 \times W}$ denotes the equivalent end-to-end channel from the BS to user~$k$ for the $m$-th symbol realization and $n_k \sim \mathcal{CN}(0,\sigma_k^2)$ represents the additive receiver noise at user~$k$. Moreover, $\mathbf{x}_{m} = \mathbf{W}_{m}\mathbf{s}_{m}$ represents the instantaneous transmit vector at the BS.

	\subsection{SWIPT Receiver Model}
	To achieve self-sustainable communications, each user is equipped with a power-splitting (PS) receiver architecture to enable SWIPT \cite{WeiYayun2024,ZhaoYingxue2023}. Specifically,  the received RF signal \(y_{m,k}\) is split in the analog domain into two branches by a power splitter. A fraction \(\sqrt{\xi_{m,k}}\) of the received signal, where \(\xi_{m,k}\in(0,1)\) stands for the power-splitting ratio, is routed to the ID circuit for data recovery. Meanwhile, the remaining component scaled by \(\sqrt{1-\xi_{m,k}}\) is delivered to the EH circuit. Consequently, the baseband signal fed into the ID circuit of the user $k$ is expressed as
	\begin{equation}
		\label{eq:y_{m,k}_ID}
		y_{m,k}^\text{ID} = \sqrt{\xi_{m,k}} y_{m,k} + \hat{n}_k = \sqrt{\xi_{m,k}} \left( \mathbf{h}_{m,k}^{H}\mathbf{x}_m + n_k \right) + \hat{n}_k,
	\end{equation}
	where $\hat{n}_k \sim \mathcal{CN}(0,\delta_k^2)$ models the additional baseband processing noise generated by signal processing. 	Concurrently, the aggregate input RF power for EH at user~$k$ is written by
	\begin{equation}
		\label{eq:p_k_in_SLP}
		p_{m,k}^\text{in}=\left( 1-\xi_{m,k}\right)\left(\left|  \mathbf{h}_{m,k}^{H} \mathbf{x}_m \right|^2+\sigma_k^2 \right).
	\end{equation}
	To capture practical hardware limitations, such as diode turn-on thresholds and saturation effects, a sigmoidal non-linear EH model is suggested in \cite{WeiYayun2024}. Under this model, the actual harvested power at user~$k$ is expressed as
	\begin{equation}
		\label{eq:E_k_nonlinear}
		E_{m,k} = \frac{\frac{Z_{k}}{1+\exp\left(-z_{k} \left(p_{m,k}^\text{in}-v_{k}\right)\right)} - Z_{k} V_{k}}{1-V_{k}}, \, \forall m,
	\end{equation}
	where $V_{k} = \frac{1}{1+\exp(z_{k} v_{k})}$, $Z_{k}$ represents the maximum output saturation power, and $z_{k}$ and $v_{k}$ are fitting parameters that capture the nonlinear characteristics of practical EH circuits. To ensure reliable EH, the harvested power must satisfy $E_{m,k} \geq E_{m,k}^\text{min}, \forall k, m$. Exploiting the strict monotonicity of the sigmoidal function, this non-convex constraint is equivalently reformulated into a linear lower bound on the input RF power:
	\begin{equation}
		\label{eq:convex_EH}
		p_{m,k}^\text{in} \geq f_{m,k}^{-1}(E_{m,k}^\text{min}), \, \forall k, m,
	\end{equation}
	where  $f_{m,k}^{-1}(E_{m,k}) = v_{k} - \frac{1}{z_{k}} \ln \left( \frac{Z_{k}}{(1-V_{k})E_{m,k} + Z_{k} V_{k}} - 1 \right).$

\subsection{Constructive Interference Metric and Region}

Unlike conventional precoding schemes that treat MUI as purely harmful, CIP exploits both CSI and instantaneous data symbols to align the phases of co-channel interference, constructively superimposing such interference onto the desired signal \cite{LiAng2020}. This phase alignment effectively drives the received symbol further inside the correct decision sector, enlarging the margin to the decision boundaries and enhancing detection reliability without incurring additional transmit power overhead.
\begin{figure}[!t]
	\centering
	\includegraphics[width=0.38\textwidth]{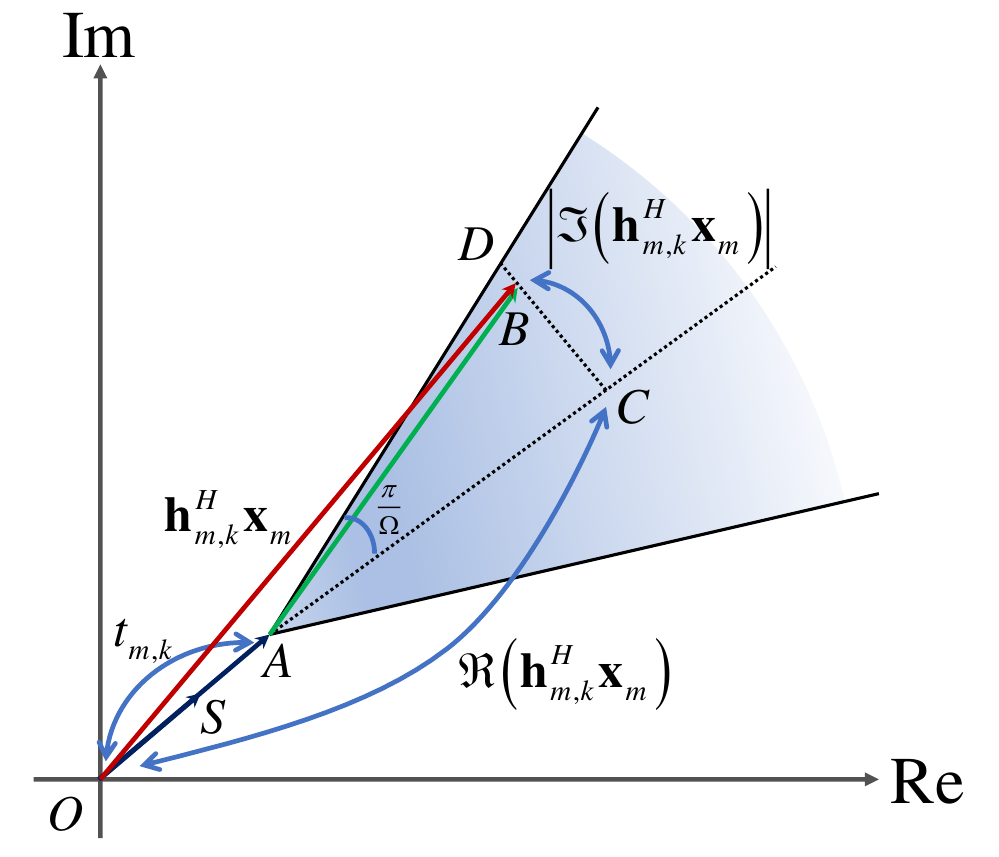}
	\caption{Geometric interpretation of the CIP for an $\Omega$-PSK constellation.}
	\label{fig:CI-region}
\end{figure}
To rigorously quantify the constructive interference condition, we examine the geometric structure of an $\Omega$-PSK constellation depicted in Fig.~\ref{fig:CI-region}, where the shaded sector defines the CI region \cite{Masouros2015}. For user~$k$ under the $m$-th symbol combination, $\overrightarrow{OS} = s_{m,k}$ represents the nominal constellation point, while $\overrightarrow{OB} = \mathbf{h}_{m,k}^{H}\mathbf{x}_{m}$ denotes the noiseless received signal synthesized by the BS transmit vector $\mathbf{x}_{m}$ and equivalent channel $\mathbf{h}_{m,k}^H$. In the absence of MUI and noise, the target signal required to satisfy the preset SNR threshold $\tau_k$ is identified by $\overrightarrow{OA} = t_{m,k} s_{m,k}$, where $t_{m,k} > 0$ is a symbol-dependent scaling factor. Considering the ID receiver noise power $\sigma_k^2 + \frac{\delta_k^2}{\xi_{m,k}}$ by \eqref{eq:y_{m,k}_ID}, the SNR requirement is given by
\begin{equation}\label{eq:SNR_target}
	\frac{\left|\mathbf{h}_{m,k}^{H}\mathbf{x}_{m}\right|^2}{\sigma_k^2 + \frac{\delta_k^2}{\xi_{m,k}}} \ge \tau_k |s_{m,k}|^2, \, \forall m , \forall k .
\end{equation}
Substituting the target constructive alignment relation $\mathbf{h}_{m,k}^{H} \mathbf{x}_{m} = t_{m,k} s_{m,k}$ into \eqref{eq:SNR_target}, the scaling parameter is explicitly determined by $t_{m,k} = \sqrt{\tau_k \left( \sigma_k^2 + \frac{\delta_k^2}{\xi_{m,k}} \right)}, \quad \forall m,\, k.$

The core principle of CIP is to actively exploit MUI to drive the received symbol further into the correct constructive decision sector, thereby enlarging its margin with respect to the decision boundaries. Specifically, the desired signal vector $\overrightarrow{OA}$ and the MUI vector $\overrightarrow{AB}$ are constructively superimposed, such that the noise-free combined vector $\overrightarrow{OB}$ lies inside the CI region. This geometric constraint is equivalent to $| \overrightarrow{CD}| \ge | \overrightarrow{CB}|$ \cite{LiAng2020}. To mathematically formulate this constraint, we perform an orthogonal decomposition of $\overrightarrow{OB}$ along the direction of  $\overrightarrow{OA}$. Then, the component aligned with the symbol direction and the corresponding orthogonal component  are given by $$|\overrightarrow{OC}|=\Re \left\{ \frac{ \mathbf{h}_{m,k}^{H} \mathbf{x}_{m} |s_{m,k}|}{s_{m,k}} \right\},\,|\overrightarrow{CB}|=\Im \left\{ \frac{ \mathbf{h}_{m,k}^{H} \mathbf{x}_{m} |s_{m,k}|}{s_{m,k}} \right\}.$$ Consequently, the maximum allowable orthogonal deviation for the received symbol staying within the CI region is determined by the distance from the projection point $C$ to the nearest boundary $D$, i.e.,  $|\overrightarrow{CD}|=\left(|\overrightarrow{OC}|-|\overrightarrow{OA}|\right)\tan \frac{\pi}{\Omega} $. Substituting these geometric quantities into the CI condition $| \overrightarrow{CD}| \ge | \overrightarrow{CB}|$ and normalizing both sides by $|s_{m,k}|$, the analytical CI constraint for user $k$ 
under every symbol realization $m$ can be derived as \footnote{For BPSK modulation ($\Omega=2$), the CI constraint reduces to $\Re \left\{ \frac{\mathbf{h}_{m,k}^{H} \mathbf{x}_{m}}{s_{m,k}} \right\}-t_{m,k} \ge 0,$
which can be handled similarly.} 
\begin{equation}
\label{eq:CI-constraint}
\left( \Re \left\{ \frac{\mathbf{h}_{m,k}^{H} \mathbf{x}_{m}}{s_{m,k}} \right\}-t_{m,k} \right) \tan \frac{\pi}{\Omega} \ge \left| \Im \left\{ \frac{\mathbf{h}_{m,k}^{H} \mathbf{x}_{m}}{s_{m,k}} \right\}\right|.
\end{equation}
For $\Omega>2$, the CI constraint in \eqref{eq:CI-constraint} serves as a key constraint in the subsequent transmit optimization formulation.

\section{Proposed CIP Designs}
From the design principle of CIP, it can be observed that CIP requires not only instantaneous CSI but also the knowledge of transmitted symbol combinations, which accounts for why it is generally referred to as SLP \cite{Gautam2020,Timotheou2016a,Khandaker2019,Timotheou2016b,ZhangShuhang2024,LiuRang2021,YangJunwen2025,LiAng2020b,WangHetong2026}. Nevertheless, the SIM-aided multiuser downlink system consists of two components, i.e., the BS and the SIM. Hence, at least one of them has to perform symbol-level optimization. To explore the performance upper bound, we first consider the design with symbol-level optimization performed at both the BS and SIM.


\subsection{Symbol-level Precoding at BS and  Symbol-level Phase-shifting at SIM (SP-SP)}
In the SP-SP scheme, the BS adjusts the transmit precoding vectors, and the SIM tunes the metasurface phase shift profiles on a symbol-by-symbol basis within a block of $M$ symbol intervals. The primary objective is to minimize the average transmit power of the BS while strictly satisfying the symbol-level CI constraint and the nonlinear EH requirement for all users. The power minimization problem is mathematically expressed as
	\begin{align}\label{P1} 
	\mathrm{\mathcal{P} 1}: &\mathop {\min }\limits_{\{\mathbf{x}_m \},\{\theta_{m,l,n}\},\{\xi_{m,k} \} } \mathop  \frac{ 1}{M}\sum_{m=1}^{M}\|\mathbf{x}_m \|^2 	\\
		\mbox{s.t.}&\quad
		\eqref{eq:convex_EH},\eqref{eq:CI-constraint} \, \tag{\ref{P1}{a}} \label{P1a} \\
		&\quad 0 < \xi_{m,k} < 1, \,\forall m,\, k ,\tag{\ref{P1}{b}} \label{P1b} \\
		&\quad 0 \le \theta_{m,l,n} < 2\pi, \, \forall m,\, l,\, n .\tag{\ref{P1}{c}} \label{P1c}
	\end{align}
In $\mathcal{P}1$, the objective function characterizes the transmit power averaged over the $M$ symbols within the considered block. Constraint \eqref{eq:convex_EH} enforces the instantaneous non-linear energy harvesting requirement, ensuring that the harvested RF power at each symbol interval $m$ meets the target threshold $E_{m,k}^\text{min}$. Constraint \eqref{eq:CI-constraint} imposes the symbol-level CI condition, thereby guaranteeing that the noiseless received symbol for user $k$ under the $m$-th symbol pattern is steered into the constructive decision region. Constraint \eqref{P1b} restricts the symbol-level power splitting ratio $\xi_{m,k}$ to the feasible open interval $(0,1)$. Finally, constraint \eqref{P1c} captures the continuous phase-shift feasibility limits of each meta-atom across all $L$ metasurface layers for every symbol realization.
	
A major challenge in solving problem $\mathcal{P}1$ arises from the tight coupling between  $\mathbf{x}_{m}$ and  $\{\theta_{m,l,n}\}$ in the constraints \eqref{eq:convex_EH} and \eqref{eq:CI-constraint}. To resolve this coupling and simplify the mathematical structure, we introduce a set of auxiliary variables defined as 
	\begin{equation}\label{eq:auxiliary_variables}
		a_{m,k} = \frac{\mathbf{h}_{m,k}^H \mathbf{x}_{m}}{s_{m,k}},\ \forall m, \, k.
	\end{equation} 
Then, $\mathcal{P}1$ can be reformulated by
	\begin{align}\label{P1.1} 
		\mathrm{\mathcal{P}1.1}: &\mathop {\min }\limits_{\{\mathbf{x}_m\},\{a_{m,k}\}, \{\theta_{m,l,n}\},\{\xi_{m,k} \}  } \mathop  \frac{ 1}{M}\sum_{m=1}^{M}\|\mathbf{x}_m \|^2 \notag \\ 
	&+\frac{ \rho}{2M} \sum_{m=1}^{M}\sum_{k=1}^{K} \left| a_{m,k}- \frac{\mathbf{h}_{m,k}^{H} \mathbf{x}_m}{s_{m,k}}\right|^2	\\
		\mbox{s.t.}\quad
		&\left( \Re \left\{ a_{m,k} \right\}-\sqrt{\tau_k \left( \sigma_k^2+\frac{\delta_k^2}{\xi_{m,k}}\right)} \right) \tan \frac{\pi}{\Omega}  \notag \\ 
		& \ge \left| \Im \left\{ a_{m,k} \right\}\right|, \forall m,\, k, \tag{\ref{P1.1}{a}} \label{P1.1a} \\
		&\left( 1-\xi_{m,k}\right)\left(\left|  a_{m,k}\right|^2+\sigma_{k}^2 \right) \geq f_k^{-1}(E_k^\text{min}),\ \forall m, \, k,\tag{\ref{P1.1}{b}} \label{P1.1b} \\
		&\eqref{P1b},\eqref{P1c}, \tag{\ref{P1.1}{c}} \label{P1.1c} 
	\end{align}
	where $\rho$ denotes the penalty parameter that controls how strongly the equality constraint \eqref{eq:auxiliary_variables} is enforced. Increasing $\rho$ strengthens the effect of the penalty term and forces the solution to closely satisfy the underlying equality relation. However, $\rho$ should not be initialized with an excessively large value, since this would make the penalty term dominate the objective of $\mathcal{P}1.1$, weaken the contribution of the original objective $\|\mathbf{x}_m\|^2$, and potentially lead to algorithm divergence. Instead, we start with a moderately small $\rho$ and gradually increase it to progressively tighten \eqref{eq:auxiliary_variables}, ultimately obtaining a feasible solution to $\mathcal{P}1$. 

To solve this problem, we develop a penalty-based two-layer iterative algorithm, where the outer-layer updates the penalty parameter $\rho$, while the inner-layer alternatively optimizes the variables $\{\mathbf{x}_m\}$, $\{a_{m,k}\},\{\theta_{m,l,n}\}$, and $\{\xi_{m,k} \}$. In the following, we assume that the $\zeta$-th outer iteration and the $\iota$-th inner iteration have been completed. Moreover, we use superscripts to denote the variables obtained after the $\zeta$-th outer and $\iota$-th inner iterations.	
	
\subsubsection{Inner-Layer Iteration}
For a fixed $\rho^{(\zeta)}$, the variables of $\mathcal{P}1.1$ are updated in an alternating manner, where each block of variables is optimized with the remaining variables held constant. This alternating optimization strategy renders the subproblems for all variable blocks tractable, and the detailed update procedures are presented in the following subsections.
	
\textbf{STEP 1 -- Updating $\{ a_{m,k}\}$:} 
Given  $\{\mathbf{x}_m^{(\iota)}\}$, $\{\xi_{m,k}^{(\iota)} \}$ and $\{\theta_{m,l,n}^{(\iota)}\}$ obtained at iteration $\iota$, the inner-layer subproblem for updating $\{a_{m,k}\}$ is  formulated as
	\begin{align}\label{P2} 
		\mathrm{\mathcal{P} 2}: &\mathop {\min 	}\limits_{\{a_{m,k}\}} \mathop  \sum_{m=1}^{M}\sum_{k=1}^{K} \left| a_{m,k}- \frac{ (\mathbf{h}_{m,k} ^{(\iota)})^{H} \mathbf{x}_m^{(\iota)}}{s_{m,k}}\right|^2	\\
		&\mbox{s.t.} \
		\eqref{P1.1a},\eqref{P1.1b}. \tag{\ref{P2}{a}} \label{P2a}	
	\end{align}
	Since both the objective function and the constraints in \eqref{P2} are completely separable across $M$ symbol intervals and $K$ users, problem  \(\mathcal{P}2\) naturally decouples into $M \times K $ independent subproblems. 
	For the user $k$ under the $m$-th symbol pattern, we aim to determine $a_{m,k}$ by minimizing its squared Euclidean distance to $\frac{(\mathbf{h}_{m,k}^{(\iota)})^H \mathbf{x}_m^{(\iota)}}{s_{m,k}}$, subject to the CI constraint and the minimum EH requirement. Using the geometric characterization of the CI region and the EH threshold, each independent subproblem of \(\mathcal{P}2\) is reduced to a real-domain projection problem as follows:
	\begin{align}\label{P2.1} 
		\mathrm{\mathcal{P} 2.1}: &\mathop {\min }\limits_{ x,y } \left( x-x_0 \right)^2+\left( y-y_0 \right)^2	\\
		\mbox{s.t.}\quad
		&x \geq |y| \cot \frac{\pi}{\Omega}+C_{m,k},\tag{\ref{P2.1}{a}} \label{P2.1a} \\
		&x^2+y^2 \geq R_{m,k}^2. \tag{\ref{P2.1}{b}} \label{P2.1b} 
	\end{align}
where $x_0=\Re\left\{ \frac{ (\mathbf{h}_{m,k}^{(\iota)})^{H} \mathbf{x}_m^{(\iota)}}{s_{m,k}} \right\}$, $y_0=\Im\left\{ \frac{ (\mathbf{h}_{m,k}^{(\iota)})^{H} \mathbf{x}_m^{(\iota)}}{s_{m,k}} \right\}$, $x=\Re\left\{ a_{m,k} \right\}$, and $y=\Im\left\{ a_{m,k} \right\}$. In addition, there are $C_{m,k}=\sqrt{\tau_k \left( \sigma_{k}^2+\frac{\delta_{k}^2}{\xi_{m,k}}\right)}$ and $R_{m,k}=\sqrt{\max\left\{ \frac{f_{m,k}^{-1}(E_{m,k}^\text{min})}{ 1-\xi_{m,k}} - \sigma_{k}^2,\, 0\right\} }.$ 
Constraint \eqref{P2.1a} defines a right-shifted wedge region, while constraint \eqref{P2.1b} specifies the exterior of a disk. Accordingly, the feasible set $\mathcal{F}$ of problem $\mathcal{P}2.1$ corresponds to the intersection of this wedge and the disk exterior. In other words, the optimal solution to problem \(\mathcal{P}2.1\) can be found by examining the location of the reference point \((x_0,y_0)\) relative to \(\mathcal{F}\) via a finite set of geometric case analyses. Let $a_{m,k}^{(\iota+1)}=x+jy$ denote the optimal solution, and define $\phi = \frac{\pi}{\Omega}$ and $\phi_0=\arctan (|y_0|,x_0)$. The scalar projection of the vector from \((C_{m,k},0)\) to \((x_0,|y_0|)\) onto the boundary ray emanating from \((C_{m,k},0)\) along \((\cos \phi,\sin \phi)\) is $d=(x_0-C_{m,k})\cos\phi+|y_0| \sin \phi$. 

We consider two cases depending on whether the wedge vertex is enclosed by the EH disk, i.e., \(R_{m,k}>C_{m,k}\), or not, i.e., \(R_{m,k}\le C_{m,k}\). When $R_{m,k} \le C_{m,k}$, the wedge region has no overlap with the disk $x^2+y^2 \le R_{m,k}^2$, thereby meaning that constraint \eqref{P2.1b} is redundant. Here, the solution is obtained by projecting $(x_0,y_0)$ onto the wedge, that is,  $a_{m,k}^{(\iota+1)}=$
	\begin{align}
		\label{eq:a_mk1}
		\begin{cases}
			x_0+jy_0, &\text{if } (x_0,y_0) \in \mathcal{F},\\
			C_{m,k}+d \cos \phi +jd \text{sgn}(y_0) \sin \phi, &\text{if } (x_0,y_0)\notin\mathcal{F}, d \geq 0,\\
			C_{m,k}, &\text{otherwise.}
		\end{cases}
	\end{align}
%

When $R_{m,k}>C_{m,k}$, the EH circle intersects the upper wedge boundary at $(x_{\mathrm{int}},y_{\mathrm{int}})$, where $x_\text{int} =C_{m,k}\sin^2\phi+\cos \phi \sqrt{R_{m,k}^2-C_{m,k}^2\sin^2\phi }$ and $ y_\text{int}=(x_\text{int}-C_{m,k})\tan\phi$. Let $\phi_{\mathrm{int}}=\arctan(\frac{y_{\mathrm{int}}}{x_{\mathrm{int}}})$. By exploiting the symmetry of $\mathcal{F}$, for an infeasible reference point, the optimal projection is attained on the feasible circular arc if $\phi_0\leq\phi_{\mathrm{int}}$, and on the feasible portion of the corresponding wedge boundary ray otherwise. Thus, the closed-form solution is given by $a_{m,k}^{(\iota+1)}=$
\begin{align}
	\label{eq:a_mk2}
	\begin{cases}
		x_0+jy_0,
		& \text{if } (x_0,y_0)\in\mathcal{F},\\[2pt]
		\displaystyle
		\frac{R_{m,k}(x_0+jy_0)}{\sqrt{x_0^2+y_0^2}},
		& \text{if } \phi_0\leq\phi_{\mathrm{int}},\\[6pt]
		C_{m,k}+\bar{d}\cos\phi
		+j\bar{d}\text{sgn}(y_0) \sin\phi,
		& \text{otherwise},
	\end{cases}
\end{align}
where $\bar{d}=\max\{d,d_{\mathrm{int}}\}$. For $(x_0,y_0)=(0,0)$, we directly set $a_{m,k}^{(\iota+1)}=R_{m,k}$. 

\textbf{STEP 2 -- Updating $\{\xi_{m,k}\}$:} 
	Given $a_{m,k}^{(\iota+1)}$, $\{\theta_{m,l,n}^{(\iota)}\}$, and $\mathbf{x}_m^{(\iota)}$, the subproblem  for updating $\{\xi_{m,k}\}$ reduces to a feasibility problem  subject to constraints \eqref{P1.1a}, \eqref{P1.1b}, and \eqref{P1b}. Constraint \eqref{P1.1a} yields the lower bound of $\xi_{m,k}$ as
	\begin{equation}
		\label{eq:xi_low}
		\xi_{m,k}^\text{low}=\frac{\tau_k \delta_{k}^2}{\left( \Re \left\{ 	a_{m,k}^{(\iota+1)} \right\}-\frac{1}{\tan \frac{\pi}{\Omega}} \left| \Im \left\{ a_{m,k}^{(\iota+1)} \right\}\right|  \right)^2-\tau_k \sigma_{k}^2 },
	\end{equation}
where the denominator is guaranteed to be positive. Meanwhile, constraint \eqref{P1.1b} imposes the upper bound of $\xi_{m,k}$ as
	\begin{equation}
		\label{eq:xi_up}
		\xi_{m,k}^\text{up}=1-\frac{f_k^{-1}(E_{m,k}^\text{min})}{\left|  a_{m,k}^{(\iota+1)}\right|^2+\sigma_{k}^2}.
	\end{equation}
When the feasible interval \([\xi_{m,k}^\text{low},\xi_{m,k}^\text{up}]\) is nonempty, all relevant constraints can be satisfied by selecting its midpoint, that is 
\begin{align}
	\label{eq:xi}
	\xi_{m,k}^{(\iota+1)}
	=\frac{\xi_{m,k}^{\text{low}}+\xi_{m,k}^{\text{up}}}{2}.
\end{align}
	
	\textbf{STEP 3 -- Updating $\{\mathbf{x}_m \}$:} 
	Given $\{a_{m,k}^{(\iota+1)} \}$, $\{\xi_{m,k}^{(\iota+1)}\}$, and $\{\theta_{m,l,n}^{(\iota)}\}$, the subproblem for optimizing $\mathbf{x}_m$ simplifies to the objective of $\mathcal{P}1.1$ with all constraints discarded. This is an unconstrained quadratic program in terms of $\mathbf{x}_m$, and its optimal solution can be easily derived in a closed form by setting the first-order gradient to zero. Therefore, the closed-form optimal solution for  $\mathbf{x}_m$ is given by $\mathbf{x}_m^{(\iota+1)} =$
	\begin{equation}\label{closed-form-x} 
		\left( \frac{\rho}{2} \sum_{k=1}^K \frac{\mathbf{h}_{m,k}^{(\iota)} (\mathbf{h}_{m,k}^{(\iota)})^H}{|s_{m,k}|^2} +\mathbf{I}_W \right)^{-1}  \frac{\rho}{2} \sum_{k=1}^K   \frac{\mathbf{h}_{m,k}^{(\iota)} a_{m,k}^{(\iota+1)}}{s_{m,k}^*} .
	\end{equation}
	
	\textbf{STEP 4 -- Updating $\{\theta_{m,l,n}\}$:} 
	Based on the updated values of $a_{m,k}^{(\iota+1)}$, $\{\xi_{m,k}^{(\iota+1)}\}$ and $\{\mathbf{x}_m^{(\iota+1)} \}$, the subproblem with respect to $\{\theta_{m,l,n}\}$ can be expressed as
	\begin{align}\label{P3} 
		\mathrm{\mathcal{P}3}: \mathop {\min 	}\limits_{\{\theta_{m,l,n}\} } \mathop \sum_{m=1}^{M}  \sum_{k=1}^{K}  \left|a_{m,k}^{(\iota+1)}- \frac{\mathbf{h}_{m,k}^{H} \mathbf{x}_m^{(\iota+1)}}{s_{m,k}}\right|^2
		\mbox{s.t.} \ 
		\eqref{P1c}.
	\end{align}
	The phase shifts across different layers are coupled through the objective in \eqref{P3}, while the constraints on the individual phase shifts are separable. This structure motivates the adoption of block coordinate descent (BCD) method, where a single phase shift $\theta_{m,l,n}^{(\iota+1)}$ is optimized while all other phase shift entries are kept fixed. For notational convenience, we define $\mathbf{h}_{m,k}^{H} \mathbf{x}_m^{(\iota+1)}=\mathbf{h}_{\text{SIM-}k}^H \mathbf{U}_{m,l}^{(\iota)} \text{diag} \left(\mathbf{V}_{m,l}^{(\iota)} \mathbf{H}_\text{BS-SIM}\mathbf{x}_m^{(\iota+1)} \right)\bm{\psi}_{m,l} $, where 	
	\begin{equation}\label{U} \notag
		\mathbf{U}_{m,l}^{(\iota)} =
		\begin{cases}
			\mathbf{\Theta}_{m,L}^{(\iota)}  \mathbf{\Xi}_L\ldots \mathbf{\Theta}_{m,l+1}^{(\iota)}  \mathbf{\Xi}_{l+1} , \quad \text{if} \; l\neq L ,
			\\ 
			\mathbf{I}_N, \quad l= L.
		\end{cases} 
	\end{equation}
	\begin{equation}\label{V} \notag
		\mathbf{V}_{m,l}^{(\iota)} =
		\begin{cases}
			\mathbf{\Xi}_l \mathbf{\Theta}_{m,l-1}^{(\iota)}  \ldots \mathbf{\Xi}_2 \mathbf{\Theta}_{m,1}^{(\iota)} , \quad \text{if} \; l\neq 1 ,
			\\ 
			\mathbf{I}_N, \quad l= 1.
		\end{cases} 
	\end{equation}
	Then, the objective term for user $k$ can be expanded as $\left|a_{m,k}^{(\iota+1)}- \frac{\mathbf{h}_{m,k}^{H} \mathbf{x}_m^{(\iota+1)}}{s_{m,k}}\right|^2=$ $$\left| a_{m,k}^{(\iota+1)}\right|^2-2\Re \left(\bm{\psi}_{m,l}^H (\mathbf{b}_{m,k}^{(\iota)})^H a_{m,k}^{(\iota+1)} \right)+\bm{\psi}_{m,l}^H \mathbf{B}_{m,k}^{(\iota)} \bm{\psi}_l, $$
	where $\mathbf{b}_{m,k}^{(\iota)}=\frac{\mathbf{h}_{\text{SIM-}k}^H \mathbf{U}_{m,l}^{(\iota)} \text{diag} \left(\mathbf{V}_{m,l}^{(\iota)} \mathbf{H}_\text{BS-SIM}\mathbf{x}^{(\iota+1)} \right)}{s_{m,k}}$ and $\mathbf{B}_{m,k}^{(\iota)}=(\mathbf{b}_{m,k}^{(\iota)})^H \mathbf{b}_{m,k}^{(\iota)}$. We update the current phase shift in the $l$-th layer with all other elements fixed. Since $\mathbf{B}_{m,k}^{(\iota)}$ is Hermitian, $\bm{\psi}_{m,l}^H \mathbf{B}_{m,k}^{(\iota)} \bm{\psi}_{m,l}$ and $\bm{\psi}_{m,l}^H (\mathbf{b}_{m,k}^{(\iota)})^H$ can be decomposed as
	\begin{align*}
		\bm{\psi}_{m,l}^H \mathbf{B}_{m,k}^{(\iota)} \bm{\psi}_{m,l}=&\psi_{m,l,n}^* \mathrm{B}_{m,k,n,n}^{(\iota)} \psi_{m,l,n}+\notag \\
		&\sum_{i=1,i \neq n}^{N} \sum_{j=1,j \neq n}^{N}\psi_{m,l,i}^* \mathrm{B}_{m,k,i,j}^{(\iota)} \psi_{m,l,j}+ \notag \\
		&2 \Re \left(\sum_{j=1,j \neq n}^{N} \psi_{m,l,n}^* \mathrm{B}_{m,k,n,j}^{(\iota)} \psi_{m,l,j}  \right),
	\end{align*} and 
	\begin{equation*}
		\bm{\psi}_{m,l}^H (\mathbf{b}_{m,k}^{(\iota)})^H= \psi_{m,l,n}^* (\mathrm{b}_{m,k,n}^{(\iota)})^* +\sum_{i=1,i \neq n}^{N} \psi_{m,l,i}^* (\mathrm{b}_{m,k,i}^{(\iota)})^*,
	\end{equation*} respectively. Note that $B_{m,k,i,j}^{(\iota)}$ is the $(i,j)$-th entry of $\mathrm{B}_{m,k}^{(\iota)}$, $\mathrm{b}_{m,k,i}^{(\iota)}$ is the $i$-th element of $\mathbf{b}_{m,k}^{(\iota)}$, and $\psi_{m,l,i}$ is the $i$-th element of $\bm{\psi}_{m,l}$.  
	After removing the terms independent of $\theta_{m,l,n}$, the simplified subproblem for phase shifts under \eqref{P1c} reads
	\begin{equation}\label{P3.1} 
		\mathop {\min }\limits_{\theta_{m,l,n} } \mathop   \Re \left(\sum_{k=1}^{K}  \psi_{m,l,n}^* \sum_{j=1,j \neq n}^{N} \left( \eta_{m,k,l,n,j}^{(\iota)}\right)  \right) ,
	\end{equation}
	where $\eta_{m,k,l,n,j}^{(\iota)}=\mathrm{B}_{m,k,n,j}^{(\iota)}\psi_{m,l,j}^{(\iota)}-(\mathrm{b}_{m,k,n}^{(\iota)})^* a_{m,k}^{(\iota+1)}$. For continuous phase shifts, the optimal update for $\theta_{m,l,n}^{(\iota+1)}$ is obtained as follows:
	\begin{equation}\label{theta} 
		\theta_{m,l,n}^{(\iota+1)}=\operatorname{mod}\left( \angle \left(\sum_{k=1}^{K} \sum_{j=1,\\ j \neq n}^{N} \left( \eta_{m,k,l,n,j}^{(\iota)} \right)  \right) - \pi,2\pi\right).
	\end{equation}
	
\subsubsection{Outer-Layer Iteration}
	Upon convergence of the inner iterations, the outer-layer convergence metric is computed as $\epsilon_\text{out}^{(\zeta)}=\sum_{m=1}^{M}\sum_{k=1}^{K} \left| a_{m,k}- \frac{\mathbf{h}_{m,k}^{H} \mathbf{x}}{s_{m,k}}\right|$. If $\epsilon_\text{out}^{(\zeta)} < \delta_\text{out}$, the algorithm terminates. Otherwise, the penalty parameter is updated according to 
	$\rho^{(\zeta+1)}=1.2\rho^{(\zeta)}$, and the algorithm proceeds to the next outer iteration. The overall algorithm is summarized in Algorithm 1.

	\begin{algorithm}[t]\label{algorithminner-I}
		\caption{The proposed optimization algorithm for $\mathcal{P} 1$.}
		\begin{algorithmic}[1]
			\STATE Initialize $\zeta = 0$, $\rho^{(0)}$,$\{\mathbf{x}_m^{(0)} \}$, $\{ \xi_{m,k}^{(0)}\}$, $\{ a_{m,k}^{(0)} \}_{m \in \mathcal{M}, k \in \mathcal{K}}$, and $\{ \theta_{m,l,n}^{(0)} \}_{m \in \mathcal{M},\, l \in \mathcal{L},\, n \in \mathcal{N}}$.
			\REPEAT	
			\STATE $\iota=0$.
			\REPEAT	
			\STATE Update $\{a_{m,k}^{(\iota+1)}\}$ according to \eqref{eq:a_mk1} or \eqref{eq:a_mk2}.
			\STATE Update $\{ \xi_{m,k}^{(\iota+1)}\}$ according to \eqref{eq:xi}.	
			\STATE Update $\{\mathbf{x}_m^{(\iota+1)} \}$ according to \eqref{closed-form-x}.		
			\STATE Update $\{\theta_{m,l,n}^{(\iota+1)}\}$ according to \eqref{theta}.		
			\STATE $\iota \gets \iota+1$.
			\UNTIL $\frac{ |\varepsilon^{(\iota)}-\varepsilon^{(\iota-1)}|}{\varepsilon^{(\iota-1)}} \leq \delta_\text{in}$ or the number of iterations $\iota$ is greater than the maximum set number. 
			\STATE set $\{ \mathbf{x}_m^{(\iota+1)}\} \to \{ \mathbf{x}_m^{(\zeta)}\}$, $\{ \xi_{m,k}^{(\iota+1)}\} \to \xi_{m,k}^{(\zeta)}\}$, \\$\{a_{m,k}^{(\iota+1)}\} \to \{a_{m,k}^{(\zeta)}\} $, and  $\{\theta_{m,l,n}^{(\iota+1)}\} \to \{\theta_{m,l,n}^{(\zeta)}\}$ 
			\STATE set $\rho^{(\zeta+1)} = 1.2\rho^{(\zeta)}$.
			\STATE $\zeta \gets \zeta+1$.
			\UNTIL $\epsilon_\text{out}$ falls below the predefined threshold $\delta_\text{out}$.
		\end{algorithmic}
	\end{algorithm}
	
	\subsubsection{Convergence and Computational Complexity Analysis}
For the inner-layer iteration,  $\{a_{m,k}\}$,$\{\xi_{m,k} \}$, $\{\mathbf{x}_m \}$, and $\{\theta_{m,l,n}\}$ are sequentially  obtained by solving their corresponding subproblems while keeping all other variables fixed, ensuring that these updates do not increase the current penalized objective. Therefore,  convergence of the inner-layer updates is guaranteed. For the outer-layer iteration, the penalty parameter is progressively increased to suppress violations of the auxiliary equality constraints, steering the iterate toward a feasible solution for the original problem.  Consequently, Algorithm 1 converges to a feasible stationary point of the original non-convex problem.
	
The computational complexity of Algorithm 1 is analyzed as follows. As is common in complexity analysis, lower-order terms and constant coefficients are neglected \cite{Bertsekas2009ConvexOT}. It is worth noting that the proposed algorithm enjoys high computational efficiency, since all variable updates admit closed-form expressions and no general-purpose convex solver is required.  Specifically, constructing SIM-assisted effective channels for all users incurs $\mathcal{O}(MK(LN^2+NW))$ arithmetic operations. In addition, the complexities of Steps 1, 2, 3, and 4 are $\mathcal{O}(MKW)$, $\mathcal{O}(MK)$, $\mathcal{O}(MKW^2+MW^3)$, and $\mathcal{O}(MLK(N^3+N^2W))$, respectively. Thus, the overall computational complexity of Algorithm 1 is  $\mathcal{O}(I_{\rm out}I_{\rm in}(MLKN^3+MLKN^2W+MKW^2+MW^3))$, where $I_{\rm in}$ and $I_{\rm out}$ denote the number of inner and outer iterations required for convergence.

\subsection{Power Allocation at BS and Symbol-level Phase-shifting at SIM (PA-SP)} 	
We also investigate an alternative transmission mode rooted in the common design paradigm of SIM-aided communications, e.g., the system models in \cite{AnJiancheng2023a}. In this scheme, the BS only optimizes the transmit power allocation among all its antennas, while the SIM performs symbol-level phase shifting to realize all CIP-based constructive interference management. Unlike the aforementioned SP-SP scheme, all symbol-level constructive-interference shaping is delegated to the SIM, which offers another feasible design option with reduced signal processing burden at the BS\footnote{It is worth noting that block-level precoding at the BS is not considered herein. In general, the BS has abundant computing and hardware resources. Once digital beamforming, which has high hardware power and cost overhead, is deployed at the BS, symbol-level CIP is favored over block-level precoding to fully harvest the performance benefit of digital beamforming. Moreover, power-allocation based SIM-aided BS communication is more widely applicable in practice, e.g., \cite{AnJiancheng2023a,FangJunjie2026,WangHetong2026}.}. 

	
In the $m$-th symbol interval, as we let $W=K$, the BS antenna amplitude allocation vector can be defined as $\mathbf{p}_m=[p_{m,1},p_{m,2},...,p_{m,K}]^T$, where $p_{m,k} \ge 0$ represents the allocated transmit amplitude for the $k$-th user (i.e., the $k$-th antenna). Each antenna sends the information symbol of its corresponding user. Thus, the instantaneous transmit vector at the BS is $\operatorname{diag} (\mathbf{s}_m)\mathbf{p}_m$.  
Accordingly, in the PA-SP scheme, the problem $\mathcal{P}1$ can be reformulated as
	\begin{align}\label{P5} 
		\mathrm{\mathcal{P} 4}: &\mathop {\min }\limits_{\{\mathbf{p}_m \},\{\theta_{m,l,n}\},\{\xi_{m,k} \} } \mathop   \frac{ 1}{M} \sum_{m=1}^{M} \|\mathbf{p}_m \|^2	\\
		\mbox{s.t.}\quad
		&\left( \Re \left\{ \frac{\mathbf{h}_{m,k}^{H} \text{diag} (\mathbf{s}_m)\mathbf{p}_m}{s_{m,k}} \right\}-t_{m,k} \right)\tan \frac{\pi}{\Omega}  \notag \\ 
		&  \ge \left| \Im \left\{ \frac{\mathbf{h}_{m,k}^{H} \text{diag} (\mathbf{s}_m)\mathbf{p}_m}{s_{m,k}} \right\}\right|, \forall m,\, k, \tag{\ref{P5}{a}} \label{P5a} \\
		&\left( 1-\xi_{m,k}\right)\left(\left|  \mathbf{h}_{m,k}^{H} \text{diag} (\mathbf{s}_m)\mathbf{p}_m \right|^2+\sigma_{k}^2 \right) \notag \\ 
		&\geq f_{m,k}^{-1}(E_{m,k}^\text{min}),\ \forall m,\, k, \tag{\ref{P5}{b}} \label{P5b} \\
		&\mathbf{p}_m \succeq 0,\eqref{P1b},\eqref{P1c}.\tag{\ref{P5}{c}} \label{P5c} 
	\end{align}

Since \(\mathcal{P}1\) and \(\mathcal{P}4\) have similar objective functions and structure of optimization constraints, we intend to solve \(\mathcal{P}4\) using the penalty-based framework (i.e., Algorithm 1) in Section III-A.  Specifically, we  introduce the auxiliary variable $a_{m,k} = \frac{\mathbf{h}_{m,k}^H \operatorname{diag}(\mathbf{s}_m)\mathbf{p}_m}{s_{m,k}}$ and reformulate the objective function as $$\|\mathbf{p}_m\|^2 + \frac{\rho}{2} \sum_{k=1}^{K} \left| a_{m,k} - \frac{\mathbf{h}_{m,k}^H \operatorname{diag}(\mathbf{s}_m)\mathbf{p}_m}{s_{m,k}} \right|^2.$$ 
The optimization procedures for $\{a_{m,k}\},\{\theta_{m,l,n}\},\{\xi_{m,k}\}$ are identical to  their counterparts derived in Section III-A, with only appropriate parameter substitutions. However, due to the non-negativity constraint $\mathbf{p}_m\succeq 0$, the unconstrained closed-form solution is no longer applicable. Furthermore, since both the objective terms and constraints are decoupled across different symbol intervals, the problem can decompose into $M$ independent per-symbol subproblems. For the  $m$-th symbol interval, the subproblem with respect to $\mathbf{p}_m$ is formulated as
 \begin{align*}
	 	\mathrm{\mathcal{P} 5}: \mathop {\min }\limits_{\{\mathbf{p}_m \} } \mathop  \|\mathbf{p}_m \|^2+\frac{ \rho}{2} \|\mathbf{a}_m^{(\iota+1)}-\mathbf{Q}_m^{(\iota+1)}\mathbf{p}_m \|^2 \,
	 	\mbox{s.t.} \, \mathbf{p}_m \ge 0,
	\end{align*}
where we define 
$\mathbf{a}_m^{(\iota+1)} = \left[a_{m,1}^{(\iota+1)}, a_{m,2}^{(\iota+1)}, \dots, a_{m,K}^{(\iota+1)}\right]^T$
$\mathbf{H}_m^{(\iota+1)} = \left[\mathbf{h}_{m,1}^{(\iota+1)}, \mathbf{h}_{m,2}^{(\iota+1)}, \dots, \mathbf{h}_{m,K}^{(\iota+1)}\right],$
and $\mathbf Q_m^{(\iota+1)}=\operatorname{diag}(\mathbf s_m)^{-1} (\mathbf H_m^{(\iota+1)})^H\operatorname{diag}(\mathbf s_m).$ Since problem \(\mathcal{P}5\) can be recast as a standard convex quadratic programming (QP) problem with respect to \(\mathbf{p}_m\), it can be efficiently solved via off-the-shelf QP solvers, such as Gurobi and CVX. As the solving procedure is developed under the penalty-based two-layer framework of Algorithm 1, its computational complexity is given by $\mathcal{O}( I_{\rm out}( I_{\rm in}( MLKN^3+MNK^2+MK^{3.5}\log(\frac{1}{\epsilon_1}) ) ) )$, where $\epsilon_1$
is the convergence tolerance adopted in the QP solver.  

\subsection{Symbol-level Precoding at BS and Block-level Phase-shifting at SIM (SP-BP)}
Although the proposed symbol-level CIP framework could yield promising performance gains, it suffers from practical implementation challenges. In particular, the SIM consists of a large number of metasurface elements. Rapid symbol-level reconfiguration of these phase shifts imposes stringent requirements on the control circuit. First, high-speed per-symbol tuning introduces nontrivial switching latency, and the settling time of each meta-atom must be shorter than the symbol duration. Second, frequent dynamic reconfiguration increases the power consumption of the driving circuits \cite{WangHetong2026}. Moreover, fast switching may introduce additional transient phase errors, while hardware imperfections such as phase quantization errors and inter-element coupling can further degrade transmission performance \cite{AnJiancheng2026}. These practical constraints limit the feasibility of symbol-by-symbol phase tuning for large-scale SIM.

To alleviate such hardware burdens, we further consider a compromise design, namely, symbol-level precoding at BS and block-level phase-shifting at SIM (SP-BP). In this scheme, the BS still conducts symbol-level CIP precoding to align MUI constructively on a per-symbol basis, while the SIM phase profile remains invariant over a block of consecutive $M$ symbols and is only updated at block boundaries. This design retains the interference shaping capability of the BS-side SLP while lowering the reconfiguration frequency of the SIM to relax the stringent timing and bandwidth demands on the control circuits.  With this design, we aim to reveal how much performance degradation is incurred when we reduce the SIM reconfiguration rate and identify a favorable balance between achievable performance and hardware reconfiguration overhead.
	
By removing the symbol index $m$ from the SIM phase-shift matrix, the phase profile \(\{\theta_{l,n}\}\)  becomes block-level over the entire block comprising $M$ symbol intervals. This simplifies the optimization into a block-level formulation, and the corresponding problem is given by
	\begin{align}\label{P4} 
		\mathrm{\mathcal{P}6}: &\mathop {\min }\limits_{\{\mathbf{x}_m \},\{a_{m,k}\},\{\theta_{l,n}\},\{\xi_{m,k} \} } \mathop  \frac{ 1}{M}\sum_{m=1}^{M}\|\mathbf{x}_{m} \|^2	\\
		\mbox{s.t.}\quad
		&\left( 1-\xi_{m,k}\right)\left(\left|  \mathbf{h}_{k}^{H} \mathbf{x}_m \right|^2+\sigma_k^2 \right)\geq f_k^{-1}(E_k^\text{min}), \, \forall m,\, k, \tag{\ref{P4}{a}} \label{P4a} \\
		&\left( \Re \left\{ \frac{\mathbf{h}_{k}^{H} \mathbf{x}_{m}}{s_{k}} \right\}-t_{m,k} \right) \tan \frac{\pi}{\Omega} 
		\ge \left| \Im \left\{ \frac{\mathbf{h}_{k}^{H} \mathbf{x}_{m}}{s_{k}} \right\}\right|,\notag  \forall m,\, k,\tag{\ref{P4}{b}} \label{P4b} \\
		&0 < \xi_{m,k} < 1, \,\forall m, k , \tag{\ref{P4}{c}} \label{P4c}  \\
		&0 \le \theta_{l,n} < 2\pi, \,\forall l,\, n . \tag{\ref{P4}{d}} \label{P4d} 
	\end{align}
Although problem \(\mathcal{P}6\) remains tractable under the penalty-based alternating optimization framework, with identical subproblems for updating \(\{\mathbf{x}_m\}\), \(\{a_{m,k}\}\), and \(\{\xi_{m,k}\}\), a distinct update rule is required for the block-level parameter \(\{\theta_{l,n}\}\). Specifically, since the SIM phase shifts \(\{\theta_{l,n}\}\) remain invariant over the entire block, their updates aggregate the constructive phase alignment over the entire symbol stream, yielding the closed-form phase shift for the $n$-th meta-atom on the layer $l$ at the $(\iota+1)$-th  iteration as $\theta_{l,n}^{(\iota+1)}=$
	\begin{equation}\label{eq:theta_update_block}
		\operatorname{mod}\left( \angle \left(\sum_{m=1}^{M}\sum_{k=1}^{K} \sum_{j=1,\\ j \neq n}^{N} \left( \eta_{m,k,l,n,j}^{(\iota)} \right) \right) - \pi,2\pi \right).
	\end{equation}
 Consistent with the prior schemes, it is still built upon the unified framework of Algorithm 1, yielding a computational complexity of $\mathcal{O}(I_{\rm out}I_{\rm in}(KLN^3+KLWN^2+MKW^2+MW^3))$. We can see that all three CIP schemes share the unified optimization framework outlined in Algorithm 1, with only minor differences in few update rules.

\section{Block-level Design at BS and SIM}
Prior work \cite{AmiriMojtaba2025} investigated block-level phase-shift optimization for SIM-aided multiuser SWIPT systems, where the BS merely performs power allocation without beamforming, which we refer to as the PA-BP scheme. Naturally, this design builds upon the prototype presented in \cite{AnJiancheng2023a,AnJiancheng2023b}, in which the BS is solely responsible for power allocation, while the SIM performs wave-domain beamforming. To bridge this gap and establish a benchmark, we jointly optimize the BS beamforming vectors and SIM phase shifts in a block-level manner, giving rise to the BP-BP scheme.
Therefore, we adopt PA-BP and BP-BP as the  benchmarks for our proposed CIP schemes for comparison. 

Under the block-level precoding framework, the BS precoding vectors $\{\mathbf{w}_k\}$, equivalent channels $\{\mathbf{h}_k^H\}$, and PS ratios $\{\xi_k\}$ remain static over an entire block, so the symbol index $m$ can be omitted. Unlike our proposed CIP schemes that align interference constructively on a symbol-by-symbol basis, this benchmark treats MUI as detrimental noise and aims to suppress it. Consequently, the transmit power minimization problem of the BP-BP scheme can be expressed as
\begin{align}\label{P7} 
		\mathrm{\mathcal{P} 7}: &\mathop {\min }\limits_{\{\mathbf{w}_k \},\{\theta_{l,n}\},\{\xi_{k} \} } \mathop  \sum_{k=1}^{K}\|\mathbf{w}_k \|^2 	\\
		\mbox{s.t.}\quad
		&\frac{ \left|  \mathbf{h}_{k}^{H} \mathbf{w}_k \right|^2 }{ \sum_{i=1,i\neq k}^{K}\left|  \mathbf{h}_{k}^{H} \mathbf{w}_i \right|^2+\sigma_k^2+\frac{\delta_k^2}{\xi_{k}}} \geq \tau_k ,\ \forall k ,\tag{\ref{P7}{a}} \label{P7a} \\
		&\left( 1-\xi_{k}\right)\left(\sum_{i=1}^{K}\left|  \mathbf{h}_{k}^{H} \mathbf{w}_i \right|^2+\sigma_k^2 \right) \geq f_k^{-1}(E_{k}^\text{min}), \, \forall k, \tag{\ref{P7}{b}} \label{P7b} \\
		&0 < \xi_{k} < 1, \,\forall k, \tag{\ref{P7}{c}} \label{P7c} \\
&\eqref{P4d} ,\tag{\ref{P7}{d}} \label{P7d} 
	\end{align}
where constraint \eqref{P7a} ensures the received SINR after PS to satisfy the threshold $\tau_k$ for ID. It should be noted that since all transmission modes are block-level, the ID and EH constraints as well as the receiver PS coefficients remain constant over the transmission of $M$ symbols. We therefore drop the corresponding subscript $m$, e.g., $E_{k}^{\min}$ in \eqref{P7b} and $\xi_k$ in \eqref{P7a}, \eqref{P7b}, and \eqref{P7c}. 
Instead of adopting conventional methods such as the semidefinite relaxation (SDR) \cite{WuQingqing2020b,WeiYayun2024}, we adapt the unified algorithmic framework developed in this paper to tackle this problem. Specifically, we introduce an  auxiliary variable $a_{k,i}$ for \(k,i \in \mathcal{K}\), together with the equality constraint \(a_{k,i}=\mathbf{h}_{k}^{H} \mathbf{w}_i\), and employ the aforementioned penalty-based two-layer iterative algorithm to handle these constraints. Within the inner-layer iteration, the update procedures for  $\{\xi_{k}\}$, $\{\mathbf{w}_i\}$ and $\{\theta_{l,n}\}$ are analogous to those derived previously, except that the symbol index $m$ is no longer involved. Specifically, similar to the update of $\{\xi_{m,k}\}$ in Step 2, the lower and upper bounds of $\xi_k$ are determined from SINR and EH constraints, and their midpoint is taken as the updated value. Following the update procedure for $\mathbf{x}_m$ in Step 3, the closed-form solution for $\{\mathbf{w}_i\}$ is directly obtained by applying the first-order optimality condition. Likewise, analogous to the update of $\{\theta_{l,n,m}\}$ in Step 4, $\{\theta_{l,n}\}$ are updated in closed form using the BCD method. For \(\{a_{k,i}\}\), the corresponding subproblem can be expressed as
	\begin{align}
		\label{P8}
		\mathrm{\mathcal{P}8}: &\mathop {\min }\limits_{\{a_{k,i}\}} \mathop  \sum_{k=1}^{K} \sum_{i=1}^{K} \left| a_{k,i} - (\mathbf{h}_{k}^{(\iota)})^{H} \mathbf{w}_i^{(\iota)} \right|^2 \\
		\text{s.t.} \quad 
		& \frac{\left| a_{k,k} \right|^2}{\sum_{i=1,i \neq k}^{K} \left| 	a_{k,i} \right|^2 + \sigma_{k}^2 + \frac{\delta_{k}^2}{\xi_{k}}} \ge \tau_k,\ \forall k, \tag{\ref{P8}{a}} \label{P8a} \\
		& (1-\xi_{k})\left(  \sum_{i=1}^{K} \left|a_{k,i} \right|^2 + \sigma_{k}^2 \right) \geq f_k^{-1}(E_k^\text{min}),\ \forall k. \tag{\ref{P8}{b}} \label{P8b} 
	\end{align}
	
 Although \(\mathcal{P}8\) is nonconvex due to constraints \eqref{P8a} and \eqref{P8b}, \(a_{k,i}\) enters both constraints exclusively via its squared magnitude. This structural property facilitates an exact equivalent reformulation, where the phase of  $a_{k,i}$ is optimized analytically. Let  $\beta_{k,i}=|a_{k,i}|^2$ and $c_{k,i}^{(\iota)}=(\mathbf{h}_{k}^{(\iota)})^{H} \mathbf{w}_i^{(\iota)}$. Given $\beta_{k,i} \geq 0$, we have $|a_{k,i}-c_{k,i}^{(\iota)}|^2 \geq (\sqrt{\beta_{k,i}}-|c_{k,i}^{(\iota)}|)^2$, where equality holds when $a_{k,i}$ and $c_{k,i}$ are phase-aligned. Since the feasible region defined by the constraints is invariant to the phase of $a_{k,i}$, such a phase alignment is optimal without loss of generality. Consequently, \(\mathcal{P}8\) can be reformulated as
\begin{align}
	\label{P8.1}
	\mathrm{\mathcal{P}8.1}: &\mathop {\min }\limits_{\{\beta_{k,i}\}} \mathop  \sum_{k=1}^{K} \sum_{i=1}^{K} \left( \beta_{k,i}-2|c_{k,i}^{(\iota)}|\sqrt{\beta_{k,i}}+|c_{k,i}^{(\iota)}|^2 \right) \\
	\text{s.t.} \quad 
	& \beta_{k,k} \ge \tau_k \left( \sum_{i=1,i \neq k}^{K}\beta_{k,i}+\sigma_{k}^2 + \frac{\delta_{k}^2}{\xi_{k}} \right),\ \forall k, \tag{\ref{P8.1}{a}} \label{P8.1a} \\
	&\sum_{i=1}^{K}\beta_{k,i} \ge \frac{f_k^{-1}(E_k^\text{min})}{(1-\xi_{k})}-\sigma_{k}^2,\ \forall k. \tag{\ref{P8.1}{b}} \label{P8.1b} \\
	&\beta_{k,i} \geq 0,\forall k,i.\tag{\ref{P8.1}{c}} \label{P8.1c}
\end{align}
It can be verified that the objective function is convex with respect to  $\beta_{k,i}$. Specifically, its second-order derivative satisfies 
$
\frac{\partial^2 \left(\beta_{k,i}-2|c_{k,i}^{(\iota)}|\sqrt{\beta_{k,i}}+|c_{k,i}^{(\iota)}|^2\right)}{\partial \beta_{k,i}^2}
=\frac{|c_{k,i}^{(\iota)}|}{2\beta_{k,i}^{3/2}}\geq0
$
for all $\beta_{k,i}>0$, and convexity is preserved at $\beta_{k,i}=0$ by continuity. Furthermore, all constraints of  \(\mathcal{P}8.1\) are affine. Hence, \(\mathcal{P}8.1\) is a convex optimization problem that can be globally solved using standard convex optimization solvers, such as CVX. Once the optimal solution $\beta_{k,i}^{(\iota+1)}$ is obtained, the globally optimal auxiliary variables of the original problem \(\mathcal{P}8\) are reconstructed as $a_{k,i}^{(\iota+1)}=\sqrt{\beta_{k,i}^{(\iota+1)}}e^{j\angle c_{k,i}^{(\iota)}}$. The overall complexity can be given by  $\mathcal{O}( I_{out}( I_{in}( KLN^3+LKWN^2+K^{3.5}\log(\frac{1}{\epsilon_2} )+W^3+KW^2 )) )$, where $\epsilon_2$
is the tolerance for the optimization process.

It should be noted that the optimization problem in the PA-BP scheme can also be solved using the framework of the proposed Algorithm 1 with corresponding modifications. Due to space limitations and since this scheme is not a contribution of this paper, the details of the  modifications are omitted here.	
\section{Numerical Evaluation}	
We consider a three-dimensional Cartesian coordinate system, where all distances are measured in meters. The BS is equipped with a uniform linear array (ULA) of $W$ antennas aligned along the $y$-axis with an inter-antenna spacing of $\frac{\lambda}{2}$. The center of the BS array lies on the $x$-axis, and the array is steered toward the SIM. The SIM comprises $L$ uniform planar array (UPA) layers, each containing $N=N_y N_z$ meta-atoms, where $N_y=N_z=\sqrt{N}$. The SIM is placed parallel to the $y$-$z$ plane, and its reference element is located at the origin $(0, 0, 0)$. $K$ users are uniformly distributed within an annular region on the $x$-$y$ plane centered at $(0, 0, 0)$, with radial distances ranging from 1~m to 2~m. The SIM is deployed in close proximity to the BS, and all users are located within the near-field region of the SIM.\footnote{It is worth noting that the proposed CIP transmission schemes and optimization algorithm are not inherently tied to the near-field spherical-wave channel model. The developed framework is also applicable to conventional far-field plane-wave scenarios, where only the channel expression needs to be replaced accordingly.} Specifically, the BS-SIM link and the SIM-user links exhibit propagation distances shorter than their corresponding Rayleigh distances, which justifies the use of near-field spherical-wave propagation models. Following the near-field channel model in \cite{FangJunjie2026}, the $(n,w)$-th entry of $\mathbf{H}_{\text{BS-SIM}}$ is expressed as
	\begin{equation}\label{eq:BS-SIM} 
		\left[\mathbf{H}_\text{BS-SIM} \right]_{n,w}=\frac{\lambda }{4\pi d_{n,w}}e^{\frac{ -j 2\pi d_{n,w} }{\lambda}},
	\end{equation} 	
	where $d_{n,w}$ denotes the distance from the $w$-th BS antenna to the $n$-th meta-atom in the first SIM layer, with $w \in \mathcal{W}$, $n \in \mathcal{N}$. Similarly, the SIM-to-user channel vector $\mathbf{h}_{\text{SIM-}k}^H$ is formulated in an analogous way to \eqref{eq:BS-SIM}. In addition,  based on the Rayleigh–Sommerfeld diffraction principle and consistent with the formulations reported in \cite{AnJiancheng2023a,AnJiancheng2023b}, the $(n,n')$-th entry of the inter-layer channel response matrix $\mathbf{\Xi}^l$ for the $l$-th layer, where $n,n' \in \mathcal{N}$ and $l \in \mathcal{L} \setminus \{1\}$, is given by
	\begin{equation}\label{eq:W} 
		[\mathbf{\Xi}^l]_{n,n'}=\frac{ A d_t}{(L-1)\left( d_{n,n'}^l\right)^2} \left( \frac{ 1}{2 \pi d_{n,n'}^l}-\frac{ j}{\lambda} \right) e^{\frac{ j 2 \pi d_{n,n'}^l}{\lambda}},
	\end{equation}
	where $A=\frac{\lambda}{2} \times \frac{\lambda}{2}  $ is the area of each meta-atom and $d_t=5 \lambda$ represents the total thickness of the SIM \cite{FangJunjie2026}. Additionally, $d_{n,n'}^l$ denotes the Euclidean distance between the $n'$-th meta-atom in the $(l-1)$-th layer and the $n$-th meta-atom in the $l$-th layer of the SIM. Unless otherwise specified, all system simulation parameters are summarized in Table \ref{parameters}.
	
	\begin{table}[!t]\footnotesize
		\centering
		\caption{Default Simulation Parameters}
		\begin{tabular}{cccc} \midrule[1pt]
			Parameter & Value\\ \midrule[1pt]
			$N_y$, $N_z$ & 7, 7\\
			$W$, $K$ & 4, 4 \\
            $M$ & 10 \\
			$\sigma_{k} ^2$, $\delta_{k}^2$ & $-50$ dBm, $-70$ dBm \textsuperscript{\cite{Timotheou2016a,Timotheou2016b}} \\
			$\lambda$ & $0.06$ m (5 GHz)  \\
			$E_{m,k}^{\min}$ or $E_{k}^{\min}$, $Z_k$& $1$ $\mu $W, $24$ mW \textsuperscript{\cite{WeiYayun2024}}\\
			$z_k$, $v_k$& $150$ $\text{W}^{-1}$, $0.014$ W \textsuperscript{\cite{WeiYayun2024}}\\
			$\tau_k$ & $10$ dB \\
			$\rho$ & $10^{-3}$\\
			$\delta_\text{in}$, $\delta_\text{out}$ & $10^{-3}$, $10^{-5}$\\
			\midrule[1pt]
		\end{tabular}
		\label{parameters}
	\end{table}
		\begin{figure}[!t]
		\centering
		\includegraphics[width=0.45\textwidth]{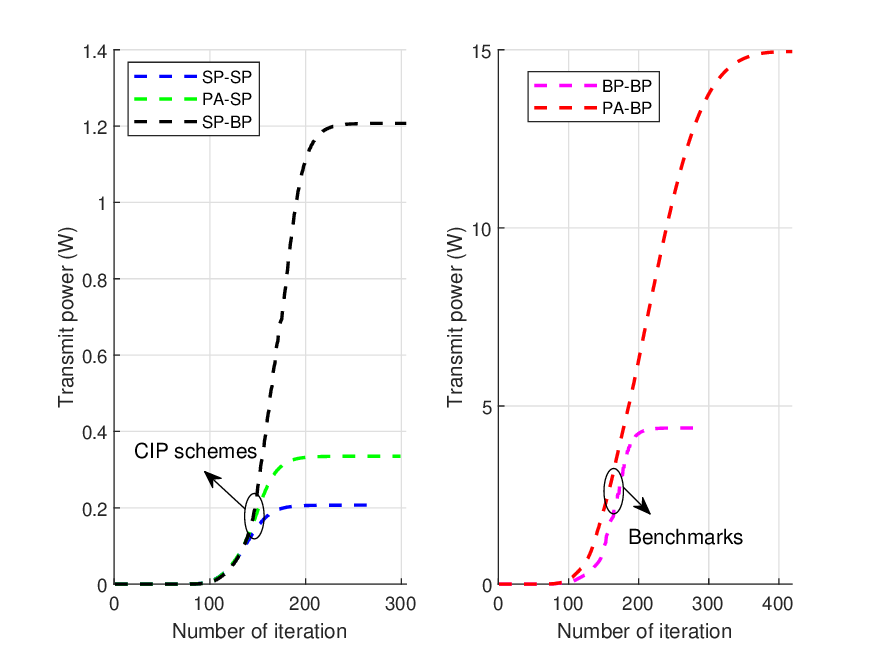}
		\caption{{Transmit power convergence curves of the proposed optimization algorithm.}}
		\label{fig:convergence}
	\end{figure}	 
	  Fig.~\ref{fig:convergence} illustrates the convergence behavior of the two-layer optimization algorithm for the three CIP schemes and the two benchmark schemes. With the framework of Algorithm~1, the solutions obtained in the early iterations violate the constraints and thus require less transmit power. As the number of iterations increases, the penalty parameter $\rho$ grows progressively, and the required transmit power rises accordingly until it finally converges to a stable value. Among the CIP schemes, SP-SP achieves the lowest transmit power, followed by PA-SP and SP-BP. Notably, all three CIP schemes require substantially less transmit power than the BP-BP and PA-BP benchmarks, demonstrating the effectiveness of exploiting constructive interference. Furthermore, PA-SP requires slightly more transmit power than SP-SP due to its restricted precoding flexibility at the BS.

		\begin{figure}[!t] 
		\centering
		\includegraphics[width=0.45\textwidth]{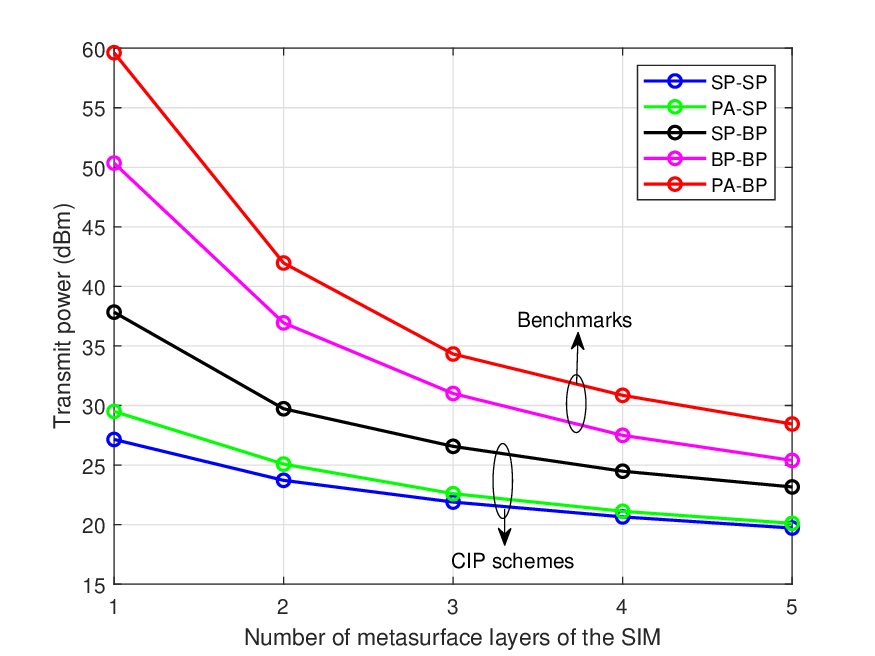}
		\caption{{Transmit power versus  number of SIM layers (i.e., $L$).}}
		\label{fig:L}
	\end{figure}
	Fig.~\ref{fig:L} shows the BS transmit power versus the number of SIM layers $L$. As $L$ increases, the transmit power decreases across all schemes, with diminishing improvements at larger $L$. This is because additional SIM layers enhance wavefront-shaping capabilities and provide greater flexibility for interference mitigation. Among the three CIP schemes, SP-SP consistently achieves the lowest transmit power, followed by PA-SP and SP-BP. Moreover, all three CIP schemes outperform the BP-BP and PA-BP benchmarks, highlighting the benefits of constructive interference exploitation. Notably, the performance gaps among the schemes gradually narrow as $L$ increases, indicating that the relative advantage of interference exploitation becomes less pronounced with enhanced SIM beamforming capabilities. In other words, the performance loss caused by the lack of interference exploitation can be partly compensated by adding SIM layers

	\begin{figure}[!t]
	\centering
	\includegraphics[width=0.46\textwidth]{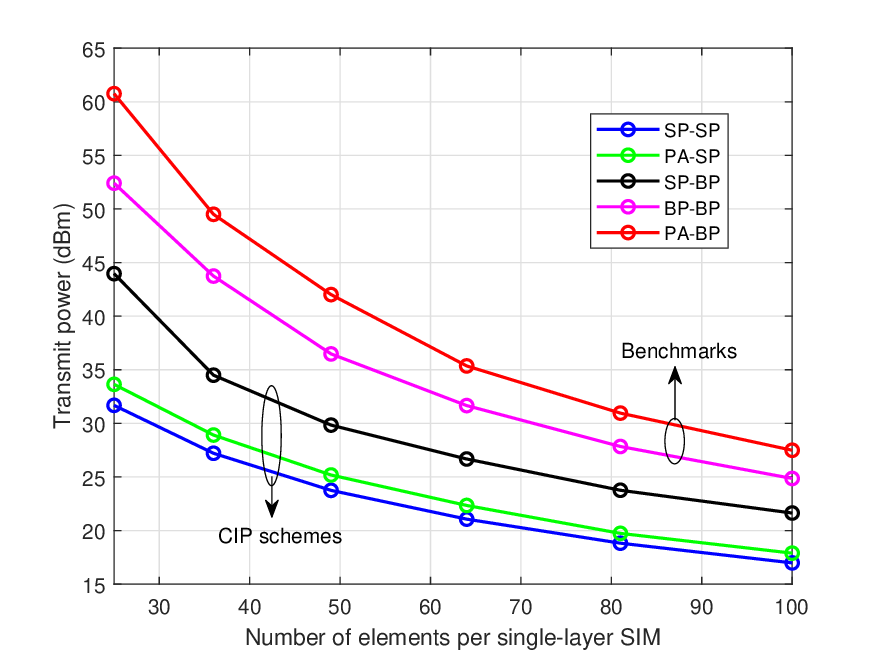}
	\caption{{Transmit power versus number of elements per layer (i.e., $N$).}}
	\label{fig:N}
\end{figure}
	In Fig.~\ref{fig:N}, we depict the transmit power behavior across varying numbers of SIM elements per layer. The required transmit power decreases across all schemes as $N$ increases, owing to the larger SIM aperture and enhanced wave-domain beamforming capabilities. Among the three CIP schemes, SP-SP consistently achieves the lowest transmit power owing to the joint symbol-level optimization of BS precoding and SIM phase shifts. PA-SP requires slightly more transmit power due to its restricted precoding flexibility at the BS, while SP-BP requires substantially more transmit power because its block-level SIM phase shifts cannot adapt to individual symbol combinations. Moreover, all three CIP schemes outperform both benchmarks, demonstrating the effectiveness of constructive interference exploitation. As $N$ increases, the performance gaps gradually narrow, indicating that the relative benefits of interference exploitation become less pronounced with enhanced SIM beamforming. Therefore, increasing the number of elements can mitigate, to a certain extent, the performance degradation caused by the absence of interference exploitation.

	\begin{figure}[!t] 
		\centering
		\includegraphics[width=0.46\textwidth]{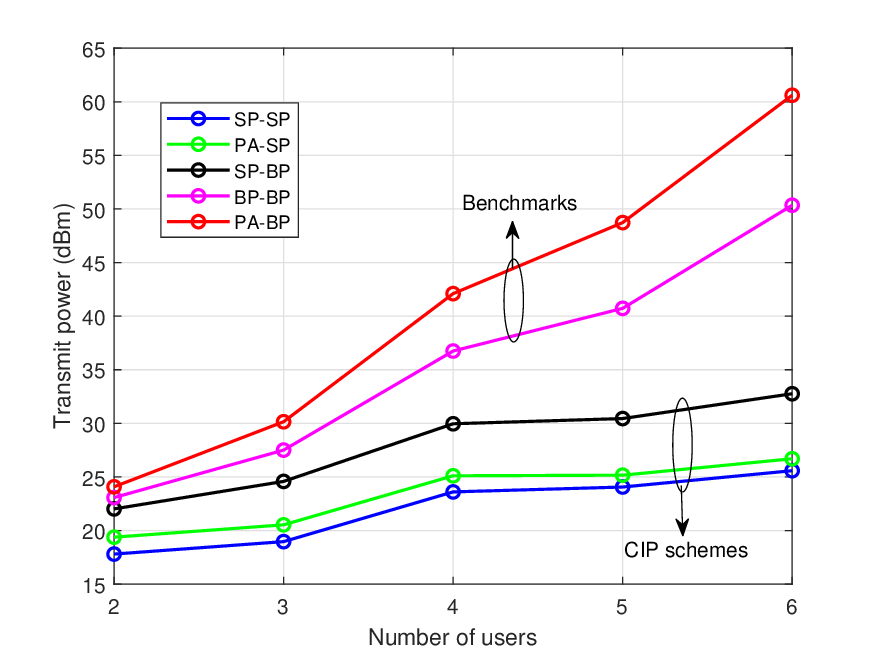}
		\caption{{Transmit power versus the number of users (i.e., $K$).}}
		\label{fig:users}
	\end{figure}
	The effect of the number of users $K$ on the BS transmit power is investigated in Fig.~\ref{fig:users}. As $K$ increases, all schemes require higher transmit power due to the growing QoS demands and intensified multiuser interference. Notably, the transmit power of the two benchmarks, BP-BP and PA-BP, increases substantially faster than that of the three CIP schemes, resulting in widening performance gaps. This advantage stems from the ability of CIP to exploit multiuser interference constructively rather than treating it solely as an impairment. Among the CIP schemes, SP-SP achieves the lowest transmit power, outperforming PA-SP by approximately $1$--$1.5$ dB owing to its greater BS precoding flexibility. In contrast, SP-BP incurs a larger power penalty due to its block-level SIM phase configuration. These findings highlight the effectiveness of symbol-level interference exploitation in supporting an increasing number of users.

    \begin{figure}[!t]
		\centering
		\includegraphics[width=0.46\textwidth]{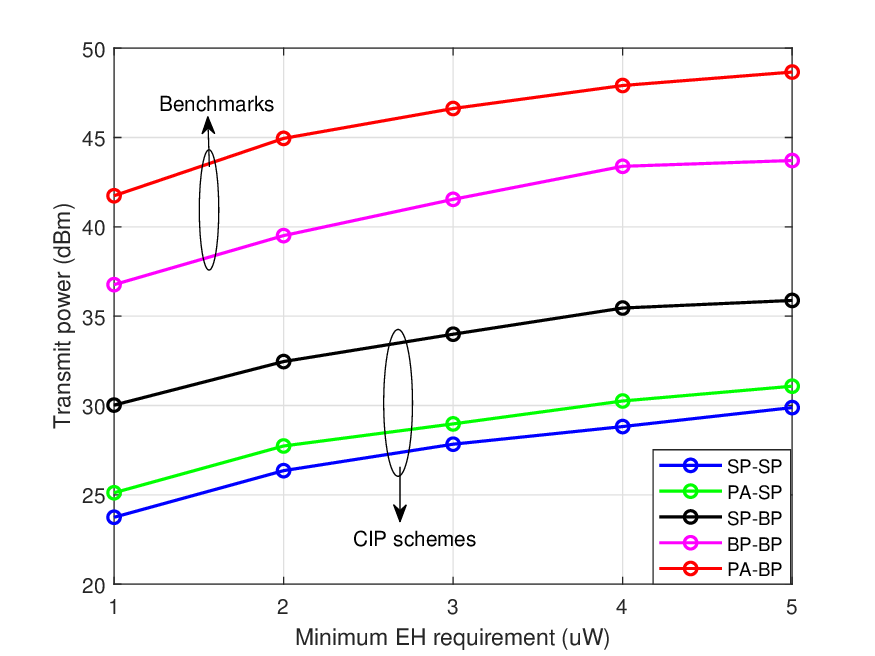}
		\caption{{Transmit power versus minimum harvested energy requirement (i.e., $E_k^\text{min}$).}}
		\label{fig:E_k}
	\end{figure}
	Fig.~\ref{fig:E_k} examines the BS transmit power under different minimum harvested energy requirements $E_k^\text{min}$. More stringent EH constraints increase the required transmit power across all schemes to meet the users' energy demands. Nevertheless, the performance gaps remain relatively stable, with the three CIP schemes consistently outperforming the BP-BP and PA-BP benchmarks. SP-SP achieves the lowest transmit power through joint optimization of the BS precoding and symbol-level SIM phase shifts. These results confirm that constructive interference exploitation remains effective even under stringent EH requirements.

	
	\begin{figure}[!t]
		\centering
		\includegraphics[width=0.46\textwidth]{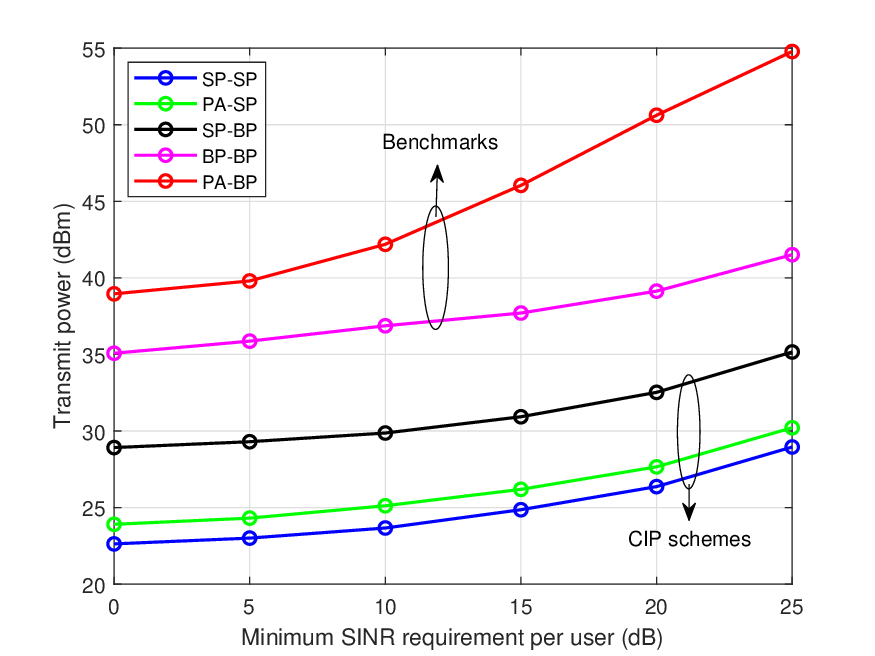}
		\caption{{Transmit power versus the minimum SINR requirement (i.e., $\tau_k$).}}
		\label{fig:SINR}
	\end{figure}
	Fig.~\ref{fig:SINR} presents the required BS transmit power versus the target SINR $\tau_k$. Higher SINR targets lead to increased transmit power across all schemes to satisfy the more stringent QoS requirements. However, the three CIP schemes exhibit more gradual power increases than the benchmarks, particularly PA-BP, whose required transmit power rises sharply at high SINR targets. This difference highlights the ability of constructive interference exploitation to reduce the power burden imposed by stringent QoS constraints. Among the CIP schemes, SP-SP requires the least transmit power, achieving approximately $1$ dB savings over PA-SP through greater BS precoding flexibility. This further demonstrates the benefits of symbol-level interference exploitation.

	\begin{figure}[!t]
		\centering
		\includegraphics[width=0.46\textwidth]{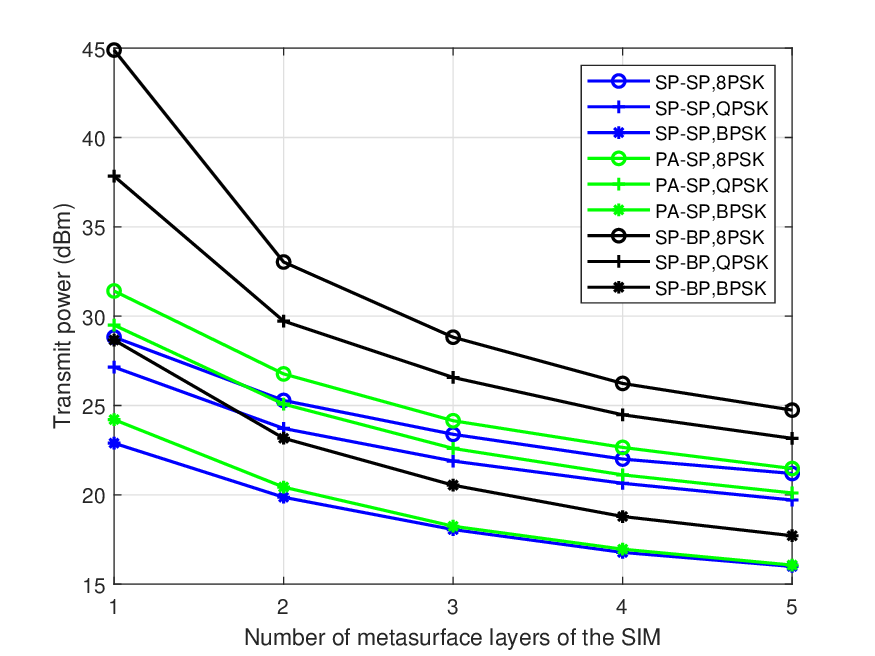}
		\caption{{Transmit power versus number of layers for different modulation orders (i.e., $\Omega$).}}
		\label{fig:modulation}
	\end{figure}
		Fig.~\ref{fig:modulation} compares the transmit power of the three CIP schemes under different modulation orders $\Omega$. For a given $L$, higher-order PSK modulation requires greater transmit power because the corresponding constructive interference regions become narrower, imposing more restrictive constraints on the received signals. Conversely, increasing $L$ reduces the required transmit power across all modulation orders, with larger improvements observed for higher-order modulation. For a given modulation order, SP-SP and PA-SP consistently require less transmit power than SP-BP, underscoring the importance of symbol-level SIM phase adaptation. SP-SP also offers a modest power advantage over PA-SP. These results demonstrate the effectiveness of joint symbol-level optimization in supporting higher-order modulation with reduced transmit power.

To summarize, among the three CIP schemes, SP-SP consistently achieves the best performance, while PA-SP closely approaches SP-SP and substantially outperforms SP-BP. This implies that the PA-SP is recommended when low implementation complexity and reduced transmit power are required.


	\section{Conclusion}
	In this paper, a SIM-enhanced CIP framework was investigated for multiuser downlink SWIPT systems. We propose three CIP modes according to the hardware capabilities of the BS and SIM, i.e., the so-called SP-SP, PA-SP,  and SP-BP.  The BS transmit power minimization problem was formulated subject to ID and EH constraints. To tackle the resulting nonconvex problem, a penalty-based two-layer iterative algorithm was developed, with closed-form solutions for the inner-layer subproblems to reduce computational complexity.  Numerical results demonstrated that all three CIP schemes outperform the BP-BP and PA-BP benchmarks, particularly under stringent SINR requirements and with increasing numbers of users. Increasing the number of SIM layers or elements further reduces the required transmit power, while symbol-level SIM phase adaptation provides substantial gains over block-level configurations.

	\bibliographystyle{IEEEtran}
	\bibliography{ReferenceRelated}

\begin{thebibliography}{10}
\providecommand{\url}[1]{#1}
\csname url@samestyle\endcsname
\providecommand{\newblock}{\relax}
\providecommand{\bibinfo}[2]{#2}
\providecommand{\BIBentrySTDinterwordspacing}{\spaceskip=0pt\relax}
\providecommand{\BIBentryALTinterwordstretchfactor}{4}
\providecommand{\BIBentryALTinterwordspacing}{\spaceskip=\fontdimen2\font plus
\BIBentryALTinterwordstretchfactor\fontdimen3\font minus
  \fontdimen4\font\relax}
\providecommand{\BIBforeignlanguage}[2]{{%
\expandafter\ifx\csname l@#1\endcsname\relax
\typeout{** WARNING: IEEEtran.bst: No hyphenation pattern has been}%
\typeout{** loaded for the language `#1'. Using the pattern for}%
\typeout{** the default language instead.}%
\else
\language=\csname l@#1\endcsname
\fi
#2}}
\providecommand{\BIBdecl}{\relax}
\BIBdecl

\bibitem{Shafique2020}
K.~Shafique, B.~A. Khawaja, F.~Sabir \emph{et~al.}, ``{Internet of Things (IoT)
  for Next-Generation Smart Systems: A Review of Current Challenges, Future
  Trends and Prospects for Emerging 5G-IoT Scenarios},'' \emph{IEEE Access},
  vol.~8, pp. 23\,022--23\,040, 2020.

\bibitem{Williams2021}
A.~J. Williams, M.~F. Torquato, I.~M. Cameron \emph{et~al.}, ``{Survey of
  Energy Harvesting Technologies for Wireless Sensor Networks},'' \emph{IEEE
  Access}, vol.~9, pp. 77\,493--77\,510, 2021.

\bibitem{Hossain2019}
M.~A. Hossain, R.~Md~Noor, K.-L.~A. Yau \emph{et~al.}, ``{A Survey on
  Simultaneous Wireless Information and Power Transfer With Cooperative Relay
  and Future Challenges},'' \emph{IEEE Access}, vol.~7, pp. 19\,166--19\,198,
  2019.

\bibitem{Ponnimbaduge2018}
T.~D. Ponnimbaduge~Perera, D.~N.~K. Jayakody, S.~K. Sharma \emph{et~al.},
  ``{Simultaneous Wireless Information and Power Transfer (SWIPT): Recent
  Advances and Future Challenges},'' \emph{IEEE Commun. Surv. \& Tutorials},
  vol.~20, no.~1, pp. 264--302, 2018.

\bibitem{Ashraf2021}
N.~Ashraf, S.~A. Sheikh, S.~A. Khan \emph{et~al.}, ``{Simultaneous Wireless
  Information and Power Transfer With Cooperative Relaying for Next-Generation
  Wireless Networks: A Review},'' \emph{IEEE Access}, vol.~9, pp.
  71\,482--71\,504, 2021.

\bibitem{Claessens2018}
S.~Claessens, C.-M. Chen, D.~Schreurs \emph{et~al.}, ``{Massive MIMO for SWIPT:
  A Measurement-Based Study of Precoding},'' \emph{2018 IEEE 19th International
  Workshop on Signal Processing Advances in Wireless Communications (SPAWC)},
  pp. 1--5, 2018.

\bibitem{ZhangRui2013}
R.~Zhang and C.~K. Ho, ``{MIMO Broadcasting for Simultaneous Wireless
  Information and Power Transfer},'' \emph{IEEE Trans. Wireless Commun.},
  vol.~12, no.~5, pp. 1989--2001, 2013.

\bibitem{Björnson2016}
E.~Björnson, E.~G. Larsson, and T.~L. Marzetta, ``{Massive MIMO: ten myths and
  one critical question},'' \emph{IEEE Commun. Mag.}, vol.~54, no.~2, pp.
  114--123, 2016.

\bibitem{Basar2024}
E.~Basar, G.~C. Alexandropoulos, Y.~Liu \emph{et~al.}, ``{Reconfigurable
  Intelligent Surfaces for 6G: Emerging Hardware Architectures, Applications,
  and Open Challenges},'' \emph{IEEE Veh. Technol. Mag.}, vol.~19, no.~3, pp.
  27--47, 2024.

\bibitem{LiuYuanwei2021}
Y.~Liu, X.~Liu, X.~Mu \emph{et~al.}, ``{Reconfigurable Intelligent Surfaces:
  Principles and Opportunities},'' \emph{IEEE Commun. Surv. \& Tutorials},
  vol.~23, no.~3, pp. 1546--1577, 2021.

\bibitem{AnJiancheng2023a}
J.~An, M.~Di~Renzo, M.~Debbah \emph{et~al.}, ``{Stacked Intelligent
  Metasurfaces for Multiuser Beamforming in the Wave Domain},'' in \emph{ICC
  2023 - IEEE Int. Conf. Commun.}, 2023, pp. 2834--2839.

\bibitem{LiuHao2025}
H.~Liu, J.~An, X.~Jia \emph{et~al.}, ``{Stacked Intelligent Metasurfaces for
  Wireless Communications: Applications and Challenges},'' \emph{IEEE Wireless
  Commun.}, vol.~32, no.~4, pp. 46--53, 2025.

\bibitem{LiZheao2026}
Z.~Li, J.~An, and C.~Yuen, ``{Stacked Intelligent Metasurface-Enhanced Wideband
  Multiuser MIMO OFDM-IM Communications},'' \emph{IEEE Trans. Wireless
  Commun.}, vol.~25, pp. 21\,040--21\,055, 2026.

\bibitem{ShiEnyu2026}
E.~Shi, J.~Zhang, Z.~Liu \emph{et~al.}, ``{Stacked Intelligent Metasurfaces for
  6G Wireless Networks: Principles, Applications, and Research Directions},''
  \emph{IEEE Wireless Commun.}, vol.~33, no.~4, pp. 14--21, 2026.

\bibitem{LiAng2020}
A.~Li, D.~Spano, J.~Krivochiza \emph{et~al.}, ``{A Tutorial on Interference
  Exploitation via Symbol-Level Precoding: Overview, State-of-the-Art and
  Future Directions},'' \emph{IEEE Commun. Surv. \& Tutorials}, vol.~22, no.~2,
  pp. 796--839, 2020.

\bibitem{WeiYayun2024}
Y.~Wei, Z.~Peng, J.~Tang \emph{et~al.}, ``{Max-Min Fair Beamforming Design for
  a RIS-Assisted System With SWIPT},'' \emph{IEEE Trans. Veh. Technol.},
  vol.~73, no.~8, pp. 12\,148--12\,153, Aug. 2024.

\bibitem{ZhaoYingxue2023}
Y.~Zhao, F.~Lin, K.~Liu \emph{et~al.}, ``{RIS-aided Rate Optimization Research
  for PS-SWIPT System},'' in \emph{Proc. IEEE Int. Conf. Inf., Commun. Netw.
  (ICICN)}, 2023, pp. 149--154.

\bibitem{CaoFulong2025}
F.~Cao, E.~Wang, Q.~Zhang \emph{et~al.}, ``{Sum Rate Optimization for
  RIS-Assisted NOMA SWIPT System with Joint Beamforming and Phase Shift
  Design},'' in \emph{Proc. IEEE Joint Conf. Inf. Commun. Eng. (JCICE)}, 2025,
  pp. 1--6.

\bibitem{WuQingqing2020b}
Q.~Wu and R.~Zhang, ``{Weighted Sum Power Maximization for Intelligent
  Reflecting Surface Aided SWIPT},'' \emph{IEEE Wireless Commun. Lett.},
  vol.~9, no.~5, pp. 586--590, May 2020.

\bibitem{WuQingqing2020a}
------, ``{Joint Active and Passive Beamforming Optimization for Intelligent
  Reflecting Surface Assisted SWIPT Under QoS Constraints},'' \emph{IEEE J.
  Sel. Areas Commun.}, vol.~38, no.~8, pp. 1735--1748, Aug. 2020.

\bibitem{ZhaoPengfei2022}
P.~Zhao, J.~Zuo, and C.~Wen, ``{Power Allocation and Beamforming Vectors
  Optimization in STAR-RIS Assisted SWIPT},'' in \emph{Proc. IEEE Int. Conf.
  Commun. Technol. (ICCT)}, 2022, pp. 1174--1178.

\bibitem{FaramarziSajad2025}
S.~Faramarzi, H.~Zarini, S.~Javadi \emph{et~al.}, ``{Energy Efficient Design of
  Active STAR-RIS-Aided SWIPT Systems},'' \emph{IEEE Trans. Wireless Commun.},
  vol.~24, no.~4, pp. 3209--3224, 2025.

\bibitem{LiYixuan2024}
Y.~Li, J.~Wang, Y.~Zou \emph{et~al.}, ``{Weighted Sum Power Maximization for
  STAR-RIS Assisted SWIPT Systems},'' \emph{IEEE Trans. Wireless Commun.},
  vol.~23, no.~12, pp. 18\,394--18\,408, Dec. 2024.

\bibitem{HuaThienDuc2026}
T.~D. Hua, M.~Mohammadi, H.~Q. Ngo \emph{et~al.}, ``{Cell-Free Massive
  MIMO-Assisted SWIPT Using Stacked Intelligent Metasurfaces},'' \emph{IEEE
  Trans. Wireless Commun.}, vol.~25, pp. 13\,056--13\,072, 2026.

\bibitem{AmiriMojtaba2025}
M.~Amiri, S.~Javadi, H.~Zarini \emph{et~al.}, ``{Stacked Intelligent
  Metasurface for Simultaneous Wireless Information and Power Transfer},'' in
  \emph{ICC 2025 - IEEE International Conference on Communications}, 2025, pp.
  4583--4588.

\bibitem{HuaThienDuc2025}
T.~D. Hua, Mohammadi, H.~Q. Ngo \emph{et~al.}, ``{SWIPT in Cell-Free Massive
  MIMO Using Stacked Intelligent Metasurfaces},'' in \emph{2025 IEEE
  International Conference on Communications Workshops (ICC Workshops)}, 2025,
  pp. 427--432.

\bibitem{WangWei2024}
W.~Wang, L.~Duan, X.~Liu \emph{et~al.}, ``{Enhancing MISO-NOMA Networks via
  Constructive Interference Precoding},'' \emph{IEEE Trans. Commun.}, vol.~72,
  no.~1, pp. 510--523, Jan. 2024.

\bibitem{LiaoZihan2023}
Z.~Liao and F.~Liu, ``{Symbol-Level Precoding for Integrated Sensing and
  Communications: A Faster-Than-Nyquist Approach},'' \emph{IEEE Commun. Lett.},
  vol.~27, no.~12, pp. 3210--3214, 2023.

\bibitem{Mayouche2019}
A.~Mayouche, D.~Spano, C.~G. Tsinos \emph{et~al.}, ``{SER -Constrained
  Symbol-Level Precoding for Physical-Layer Security},'' in \emph{2019 IEEE
  Conference on Communications and Network Security (CNS)}, 2019, pp. 1--5.

\bibitem{Gautam2020}
S.~Gautam, J.~Krivochiza, A.~Haqiqatnejad \emph{et~al.}, ``{Boosting SWIPT via
  Symbol-Level Precoding},'' in \emph{Proc. IEEE Workshop Signal Process. Adv.
  Wirel. Commun. (SPAWC)}, 2020, pp. 1--5.

\bibitem{Timotheou2016a}
S.~Timotheou, G.~Zheng, C.~Masouros \emph{et~al.}, ``{Exploiting Constructive
  Interference for Simultaneous Wireless Information and Power Transfer in
  Multiuser Downlink Systems},'' \emph{IEEE J. Sel. Areas Commun.}, vol.~34,
  no.~5, pp. 1772--1784, May 2016.

\bibitem{Khandaker2019}
M.~R.~A. Khandaker, C.~Masouros, K.-K. Wong \emph{et~al.}, ``{Secure SWIPT by
  Exploiting Constructive Interference and Artificial Noise},'' \emph{IEEE
  Trans. Commun.}, vol.~67, no.~2, pp. 1326--1340, Feb. 2019.

\bibitem{ZhangShuhang2024}
S.~Zhang, B.~Di, and H.~Zhang, ``{Energy Efficient Symbol Level Precoding
  Design in a RIS Assisted Communication System},'' \emph{IEEE Commun. Lett.},
  vol.~28, no.~5, pp. 1141--1145, May 2024.

\bibitem{YangJunwen2025}
J.~Yang, A.~Li, X.~Liao \emph{et~al.}, ``{Reconfigurable Intelligent Surfaces
  Enhanced Symbol Level Interference Exploitation Precoding},'' \emph{IEEE
  Wireless Commun. Lett.}, vol.~14, no.~7, pp. 2044--2048, Jul. 2025.

\bibitem{LiAng2020b}
A.~Li, L.~Song, B.~Vucetic \emph{et~al.}, ``{Interference Exploitation
  Precoding for Reconfigurable Intelligent Surface Aided Multi-User
  Communications With Direct Links},'' \emph{IEEE Wireless Commun. Lett.},
  vol.~9, no.~11, pp. 1937--1941, Nov. 2020.

\bibitem{LiuRang2021}
R.~Liu, M.~Li, Q.~Liu \emph{et~al.}, ``{Joint Symbol-Level Precoding and
  Reflecting Designs for IRS-Enhanced MU-MISO Systems},'' \emph{IEEE Trans.
  Wireless Commun.}, vol.~20, no.~2, pp. 798--811, Feb. 2021.

\bibitem{WangHetong2026}
H.~Wang, Y.~Cao, T.~Lv \emph{et~al.}, ``{Stacked Intelligent Metasurfaces-Based
  Electromagnetic Wave Domain Interference-Free Precoding},'' \emph{IEEE Trans.
  Wireless Commun.}, vol.~25, pp. 10\,775--10\,790, 2026.

\bibitem{AnJiancheng2026}
J.~An, C.~Yuen, M.~D. Renzo \emph{et~al.}, ``{Stacked Intelligent
  Metasurface-Aided Wave-Domain Signal Processing: From Communications to
  Sensing and Computing},'' \emph{IEEE Commun. Surveys Tuts.}, vol.~28, pp.
  7021--7047, 2026.

\bibitem{AnJiancheng2023b}
J.~An, C.~Xu, D.~W.~K. Ng \emph{et~al.}, ``{Stacked Intelligent Metasurfaces
  for Efficient Holographic MIMO Communications in 6G},'' \emph{IEEE J. Sel.
  Areas Commun.}, vol.~41, no.~8, pp. 2380--2396, Aug. 2023.

\bibitem{Masouros2015}
C.~Masouros and G.~Zheng, ``{Exploiting Known Interference as Green Signal
  Power for Downlink Beamforming Optimization},'' \emph{IEEE Trans. Signal
  Process.}, vol.~63, no.~14, pp. 3628--3640, Jul. 2015.

\bibitem{Timotheou2016b}
S.~Timotheou, G.~Zheng, C.~Masouros \emph{et~al.}, ``{Symbol-level precoding in
  MISO broadcast channels for SWIPT systems},'' in \emph{Proc. IEEE Int.
  Telecommun. Conf. (ICT)}, 2016, pp. 1--5.

\bibitem{Bertsekas2009ConvexOT}
\BIBentryALTinterwordspacing
D.~P. Bertsekas, ``{Convex Optimization Theory},'' 2009. [Online]. Available:
  \url{https://api.semanticscholar.org/CorpusID:117792867}
\BIBentrySTDinterwordspacing

\bibitem{FangJunjie2026}
J.~Fang, C.~Zhang, J.~An \emph{et~al.}, ``{Stacked Intelligent
  Metasurface-Assisted Multiuser Systems With Transceiver Hardware
  Impairments},'' \emph{IEEE Trans. Commun.}, vol.~74, pp. 9422--9436, 2026.

\end{thebibliography}

\end{document}